\documentclass[prd,onecolumn,notitlepage,nofootinbib,
superscriptaddress,showpacs,showkeys]{revtex4-2}

\usepackage{amsfonts}
\usepackage{graphicx}
\usepackage{dcolumn}
\usepackage{amsmath}
\usepackage{amssymb}
\usepackage[T1]{fontenc}
\usepackage[utf8]{inputenc}
\usepackage{esint}
\usepackage[english]{babel}
\usepackage[usenames,dvipsnames]{color}
\usepackage{ulem}
\usepackage{nicefrac}
\usepackage{bm}
\usepackage{tikz}
\usepackage{braket}
\usepackage{booktabs}
\usepackage{algorithm}
\usepackage{ragged2e}
\usepackage{algpseudocode}
\usepackage{hyperref}

\begin{document}
	
	\title{Spectral Physics-Informed Neural Networks for Excited Quasinormal Modes of Black Holes}
	
	\author{Brandon Cerón Vega}
	\email{bceronv1500@alumno.ipn.mx}
	\affiliation{Departamento de F\'isica, Escuela Superior de F\'isica y Matem\'aticas, Instituto Polit\'ecnico Nacional, Unidad Profesional Adolfo López Mateos, Edificio 9,  Ciudad de México 07738, Mexico}
	
	\author{Alfredo López-Ortega}
	\email{alopezo@ipn.mx}
	\affiliation{Departamento de F\'isica, Escuela Superior de F\'isica y Matem\'aticas, Instituto Polit\'ecnico Nacional, Unidad Profesional Adolfo López Mateos, Edificio 9,  Ciudad de México 07738, Mexico}

	\begin{abstract}
		We investigate the application of the spectral physics-informed neural networks to
		the computation of black hole quasinormal frequencies (QNFs) with emphasis on
		the excited modes. Traditional physics-informed neural networks (PINNs) architectures identify the fundamental mode
		robustly but face significant difficulties for finding the overtones. We explored
		several regularization strategies to overcome this limitation, and we propose a
		validation protocol by which we consider a frequency valid only when it appears
		reproducibly across independent runs. We then use a spectral PINN formulation
		based on Chebyshev polynomials, in which the only trainable parameters are the
		complex coefficients of the expansion and the frequency itself. Using an anticollapse term and sigmoid barriers acting on the components of
		$\omega$, to test the usefulness of the spectral PINNs, we apply the methodology to the P\"oschl--Teller potential, to
		gravitational perturbations of the Schwarzschild black hole, and to the
		Klein--Gordon field in the dimensionally reduced BTZ black hole. Using a few tens of
		trainable parameters and requiring no prior knowledge of the frequencies sought, we reproduce six excited frequencies of the first system to machine precision, the first four frequencies of the second, and ten consecutive frequencies of the third. 
		Spectral PINNs are therefore a promising alternative for computing excited QNFs.
		We identify spectral bias as the main limitation of the method, which points to
		the need for new strategies able to reach higher excited modes.
	\end{abstract}
	
	\maketitle
	
	\section{Introduction}
	\label{sec:int} 
	
This work presents a study of spectral PINNs for the computation of QNFs associated with black hole perturbations together with a review of conventional PINN approaches previously applied to this problem. Since Raissi {et~al.}
\cite{Raissi:2019PINN} introduced them, PINNs have proved a powerful tool for
solving physical problems governed by differential equations subject to initial
and boundary conditions. Jin {et~al.}~\cite{Jin:2020eigen} later extended
the methodology to eigenvalue problems, showing that PINNs can also approximate
the eigenvalues and eigenfunctions of a variety of physical systems.

Cornell {et~al.}~\cite{Cornell:2022enn} first explored the application of
these techniques to quasinormal frequencies, using PINNs in an unsupervised
scheme to obtain the quasinormal modes of black holes. Several contributions
followed~\cite{Luna:2022rql,AitHaddou:2023,Patel:2024,Cornell:2024azz,Luna:2024spo,Lobos:2025}, examining both
supervised and unsupervised approaches to the problem. All of them report the
fundamental mode alone, with the single exception of the supervised scheme of
\cite{Cornell:2024azz}, which reaches the first excited mode by training on
labeled data computed with other numerical methods. These developments established the
conceptual and methodological groundwork that motivates the present
investigation.

Our main motivation was to investigate whether excited QNFs can be
computed with PINNs. In a first stage, following the conventional PINN
framework, we explored different regularization strategies, designing
loss functions intended to modify the optimization dynamics and promote
convergence toward modes other than the fundamental one. These
strategies focused on modifying the value of $\omega$ or the shape of
the loss landscape in an attempt to guide the optimization toward
excited modes. However, none of the approaches we implemented produced
overtones reliably, suggesting that modifying the optimization process
alone is insufficient to capture the functional structure that
distinguishes an excited mode from the fundamental one.

That observation led to the central proposal of this work: reformulating the
problem through an architecture inspired by pseudospectral methods
\cite{Boyd2000} since these have proven effective for calculating QNFs (see Refs.~\cite{Jansen:2017oag,Hatsuda:2021,Fortuna:2023,Konoplya:2023,Chung:2023} for some examples). Once the asymptotic behavior at the boundaries has been
factored out, the regular part of the solution admits a polynomial
representation in several cases of interest, so we developed a spectral PINN
formulation based on Chebyshev polynomials, following the representation
introduced by Pombo and Pizzuti~\cite{Pombo:2025urp, Pombo:2026xsj} for problems whose eigenvalues are complex numbers. Combined with sigmoid barriers acting on the components of $\omega$
and with an anticollapse term, this strategy computes excited quasinormal modes
with high accuracy in three different physical systems while reducing the
number of trainable parameters by orders of magnitude with respect to
conventional network architectures. It does so without prior knowledge of the
frequencies being sought, in contrast with the supervised scheme of~\cite{Cornell:2024azz}, which reaches the first overtone but requires a reference value or a known starting frequency.

We also identify an important limitation of the methodology: spectral bias. As
the mode number grows, so does the degree of the polynomial representation
required, which hinders convergence toward higher overtones and favors the
appearance of spurious solutions. Reading our three test systems together shows
that the required degree does not depend on the mode number alone: the increment
per overtone is the same everywhere, but the baseline degree differs from system
to system and reflects the algebraic complexity of the equation for the regular
part of the solution. 

The paper is organized as follows. Section~\ref{sec:pinns} introduces PINNs,
describing how differential equations and boundary conditions enter in the loss
function, comparing soft and hard boundary conditions, and reviewing the
treatment of eigenvalue problems. Section~\ref{sec:qnf} states the quasinormal
boundary value problem and presents the three physical systems that serve as
test cases: the P\"oschl--Teller potential, gravitational perturbations of the
Schwarzschild black hole, and the Klein--Gordon field in the dimensionally
reduced BTZ (DRBTZ) black hole. For each of them, we analyze the asymptotic behavior of
the solution, propose a suitable ansatz, and obtain the differential equation
governing the regular part. Section~\ref{sec:background} reviews the literature
on PINNs applied to quasinormal frequencies and describes our earlier attempts
with conventional architectures. Section~\ref{sec:pinn} develops the spectral
formulation. Section \ref{sec:metho_code} presents the proposed methodology and the implementation of the developed code together with the validation protocol designed to assess the recovery of excited QNFs. Section~\ref{sec:results} presents the results, and
Section~\ref{sec:conclusions} collects our conclusions. An ablation study to investigate the contributions of the terms in the loss function is given in Appendix~\ref{app:ablation}, and a comparison of our results with those of a conventional PINN is presented in Appendix~\ref{app:comparison}. 
	
	
\section{Physics-Informed Neural Networks}
\label{sec:pinns}
Neural networks owe much of their initial success to the availability of large amounts of data. However, this requirement can become a major limitation in problems where data are scarce or even unavailable, as is often the case in theoretical physics. PINNs overcome this limitation by embedding the physical laws that describe the system within the training process instead of depending exclusively on experimental or observational data.

The application of neural networks to the solution of differential equations was first explored in the pioneering work of Lagaris {et~al.}~\cite{Lagaris:1998}. Later, Raissi {et~al.}~\cite{Raissi:2019PINN} introduced the formulation that is now commonly associated with PINNs. They proposed a general framework in which the differential equation, together with the initial and boundary conditions, are incorporated into the loss function. This allows neural networks to be trained even in the absence of observational data.
\subsection{Formulation}
Consider a partial differential equation parameterized by
$\lambda$ 
\begin{equation}
	F\left( \mathbf{x};
	\frac{\partial u}{\partial x_1}, \dots, \frac{\partial u}{\partial x_d};
	\frac{\partial^2 u}{\partial x_1^2}, \dots,
	\frac{\partial^2 u}{\partial x_d^2};
	\lambda \right) = 0 ,
	\label{eq:pde_general}
\end{equation}
whose solution $u(\mathbf{x})$ depends on $\mathbf{x} = (x_1, \dots, x_d)$ that denotes the spatial variables defined over a domain $\Omega \subset \mathbb{R}^d$. The equation carries boundary conditions
of the form
\begin{equation}
	B(u, \mathbf{x}) = 0 .
	\label{eq:boundary_general}
\end{equation}

A PINN approximates the solution by a network $\hat{u}$ whose trainable
parameters are the weights $\mathbf{W}^{(l)}$ and biases $\mathbf{b}^{(l)}$ of
each layer. Unlike supervised learning, the method operates on unlabeled
collocation points. We distribute a set $\mathcal{T}_f \subset \Omega$ of
interior points, where we enforce the differential equation, and a set
$\mathcal{T}_b \subset \partial\Omega$ of boundary points, where we enforce the
boundary conditions. The loss function combines both contributions~\cite{Cornell:2022enn},
\begin{equation}
	\mathcal{L}(\theta; \mathcal{T}) =
	w_{\mathrm{PDE}} \, \mathcal{L}_{\mathrm{PDE}}(\theta; \mathcal{T}_f)
	+ w_b \, \mathcal{L}_b(\theta; \mathcal{T}_b),
	\label{eq:pinn_loss}
\end{equation}
where $\theta = \left\{\mathbf{W}^{(l)}, \mathbf{b}^{(l)}\right\}_{l=1,\dots,L}$ denotes the set of trainable parameters associated with the $L$ hidden layers of the neural network and~\cite{Cornell:2022enn} 
\begin{equation}
	\mathcal{L}_{\mathrm{PDE}}(\theta;\mathcal{T}_f)
	= \frac{1}{|\mathcal{T}_f|}
	\sum_{\mathbf{x}\in\mathcal{T}_f} R(\mathbf{x})^2 ,
	\qquad
	\mathcal{L}_b(\theta;\mathcal{T}_b)
	= \frac{1}{|\mathcal{T}_b|}
	\sum_{\mathbf{x}\in\mathcal{T}_b}
	\left(B(\hat{u},\mathbf{x})\right)^2 .
	\label{eq:loss_terms}
\end{equation}
The residual
$R(\mathbf{x})$ is the quantity obtained by substituting the network
approximation $\hat{u}$ and its derivatives into \eqref{eq:pde_general}. It
vanishes identically over the whole domain when $\hat{u}$ coincides with the
exact solution, so training the PINN amounts to minimizing this residual at the
collocation points. The coefficients $w_{\mathrm{PDE}}$ and $w_b$ control the
relative contribution of each term, and balancing them properly is important for
both the stability of the training and the accuracy of the solution.

\subsection{Soft and Hard Boundary Conditions}
Boundary conditions determine the physical behavior that the approximate
solution must satisfy, and the way we impose them has a substantial effect on
the training. Two approaches are available.

The soft approach is the one described above: we add the term
$\mathcal{L}_b$ to the loss function so that the network penalizes any violation
of the boundary conditions during training. Since the conditions are enforced
only through the optimization and never exactly, the network may fail to satisfy
them adequately even after thousands of epochs, particularly on irregular
domains.

The hard approach instead modifies the architecture so that the boundary
conditions hold exactly at every stage of training. Suppose we seek a function
$h(x)$ that solves a differential equation and satisfies $h(1)=0$. Rather than
approximating $h$ directly by the network output $N_\theta(x)$, we write
\begin{equation}
	h(x) = (x-1)\,N_\theta(x) ,
	\label{eq:hard_bc}
\end{equation}
which yields $h(1)=0$ regardless of the values that the trainable parameters take.
The boundary condition becomes part of the architecture and no longer depends on
the optimization. This construction shrinks the space of candidate solutions to
those that are already physically admissible, improves convergence, and removes
the need for the term $\mathcal{L}_b$ in \eqref{eq:pinn_loss}. We use this idea
throughout the present work.
\subsection{Eigenvalue Problems}
Jin {et~al.}~\cite{Jin:2020eigen} first showed that PINNs can
recover eigenvalues and eigenfunctions simultaneously for equations of the form
\begin{equation}
	\mathcal{D}[\nu(x)] = \lambda \nu(x) ,
	\label{eq:eigenvalue}
\end{equation}
where $\mathcal{D}$ is a differential operator, $\nu(x)$ the eigenfunction and
$\lambda$ the eigenvalue. Equation \eqref{eq:eigenvalue} belongs to the class
described in \eqref{eq:pde_general}, so the PINN framework applies directly. The
essential modification is to treat the eigenvalue as an additional trainable
parameter so that the full set becomes~\cite{Cao:2025}
\begin{equation}
	\theta = \left\{\mathbf{W}^{(l)},\, \mathbf{b}^{(l)}\right\}_{l=1,\dots,L}
	\cup \{\lambda\} .
	\label{eq:eigen_params}
\end{equation}
The weights and biases govern the shape of the eigenfunction, while $\lambda$ is
optimized concurrently to approximate the eigenvalue.

This coupled optimization introduces difficulties absent from standard PINN
applications. The loss surface acquires additional structure, and the multiple
eigenvalues of the problem appear as multiple local minima, so the network may
converge to any of them depending on the initialization. To address this, Ref.
\cite{Jin:2020eigen} supplements the residual with regularization terms that
penalize trivial solutions for both the eigenfunction and the eigenvalue 
together with a driving term intended to push the optimization toward regions
of the spectrum associated with larger eigenvalues and thereby recover excited
states. These regularization terms were constructed heuristically and lack a direct
physical interpretation.

In response, Ref.~\cite{Jin:2022cad} replaced them with
constraints derived from genuine physical properties of Hermitian eigenvalue
problems: a normalization condition, an orthogonality term that penalizes
overlap with previously found eigenfunctions, and an architecture that enforces
the parity of the solution when the potential is symmetric. Applied to the
finite well, multiple-well systems and the radial hydrogen atom, this
formulation recovers several bound states with relative errors of order one
percent, and it improves both stability and accuracy compared with the heuristic approach.
	
	\section{Quasinormal Frequencies of Black Holes}
	\label{sec:qnf}
	The study of perturbations in the neighborhood of black holes provides a
	fundamental tool for understanding their dynamics and physical properties. In
	this context, the QNFs emerge as characteristic
	quantities that describe how the spacetime responds to external perturbations.
	These frequencies correspond to damped oscillation modes and can be interpreted
	as the eigenvalues of a non-Hermitian spectral problem, which reflects the
	dissipative nature of the gravitational system.
	
	In contrast to normal modes in conservative systems, quasinormal frequencies are generally complex-valued. The real part of a QNF determines the oscillatory frequency of the system, whereas its imaginary part governs the temporal decay of the perturbation. Consequently, QNFs provide direct insight into black hole properties, including their mass, charge, and angular momentum, making them useful for analyzing the stability of these objects and characterizing their physical properties.
	
	We study the QNFs by considering the equation of motion for a test field evolving on the black hole’s gravitational background. For a broad class of relevant cases, this equation can be recast as a second-order Schr\"odinger-like ordinary differential equation~\cite{Konoplya:2011qq}
	\begin{equation}
		\frac{d^2 \Psi}{dr_*^2} + \left(\omega^2 - V(r_*)\right)\Psi = 0,
		\label{ec_schro}
	\end{equation}
	where $r_*$ denotes the tortoise coordinate and $V(r_*)$ is an effective potential
	that depends on the geometry of the spacetime and on the type of field under consideration. In what follows, we assume a time dependence of the form $\exp(-i\omega t)$.
	
	Defining the QNFs requires imposing boundary conditions that reflect the physical
	nature of the problem. At the event horizon, we require the perturbations to be
	purely~ingoing
	\begin{equation}
		\Psi \sim e^{-i\omega r_*}, \quad r_* \to -\infty,
		\label{eq:ingoing}
	\end{equation}
	since no signal can escape from the interior of the black hole. The behavior in
	the asymptotic region, on the other hand, depends on the type of spacetime we
	consider. For asymptotically flat black holes, we require the perturbations to be
	purely outgoing at infinity~\cite{Berti:2009kk}
	\begin{equation}
		\Psi \sim e^{i\omega r_*}, \quad r_* \to +\infty,
		\label{eq:outgoing}
	\end{equation}
	whereas in asymptotically anti-de Sitter geometries, the physical condition
	is that the fields vanish at infinity 
	\begin{equation}
		\Psi \to 0, \quad r \to \infty.
		\label{eq:vanish}
	\end{equation}
	These previous boundary conditions select a discrete set of complex values of $\omega$,
	which constitute the spectrum of QNFs.
	
	These complex frequencies are relevant to several important physical phenomena, ranging from the classical stability of black holes and the generation of gravitational waves during merger events to their role in holographic descriptions within the gauge/gravity correspondence.
	
	\subsection{P\"oschl--Teller Potential}
	The P\"oschl--Teller potential is an exactly solvable model that captures the
	essential features of the effective potentials arising in the study of black
	hole perturbations. Its value lies in the fact that it admits analytic
	expressions for the QNFs, which makes it an ideal test case
	for validating numerical methods and analytic approximations. This potential also
	reproduces approximately the shape of the effective potential of certain black holes, particularly near its maximum, which justifies its use as a
	simplified model in the study of quasinormal modes.
	
	We consider the Schr\"odinger-like equation~\cite{Ferrari:1984zz,Berti:2009kk}
	\begin{equation}
		\frac{d^2 \Psi}{dr_*^2}
		+ \left[\omega^2
		- \frac{V_0}{\cosh^2\left(\alpha (r_* - r_*^0)\right)}\right]\Psi = 0,
		\label{eq:pt_schro}
	\end{equation}
	where $V_0$ is the height of the potential, $\alpha$ characterizes its width and
	$r_*^0$ is the point at which the potential attains its maximum. To solve this equation, we introduce the variable
	\begin{equation}
		\xi = \frac{1}{1 + e^{-2\alpha (r_* - r_*^0)}},
		\label{eq:pt_xi}
	\end{equation}
	which maps the region $r_* \in (-\infty, \infty)$ onto $\xi \in (0,1)$. In terms
	of this new variable, the differential equation becomes
	\begin{equation}
		\xi(1-\xi)\frac{d^2\Psi}{d\xi^2}
		+ (1-2\xi)\frac{d\Psi}{d\xi}
		+ \left[\frac{\omega^2}{4\alpha^2\xi(1-\xi)}
		- \frac{V_0}{\alpha^2}\right]\Psi = 0.
		\label{eq:pt_transformed}
	\end{equation}
	We now bring Equation~\eqref{eq:pt_transformed} to hypergeometric form. We look for
	solutions of the form
	\begin{equation}
		\Psi(\xi) = \xi^{A}(1-\xi)^{B} \chi(\xi),
		\label{eq:ec_fronteras_pt}
	\end{equation}
	choosing the exponents $A$ and $B$ so as to capture the behavior sought at the
	boundaries. Taking
	\begin{equation}
		A = - \frac{i\omega}{2\alpha}, \qquad B = -\frac{i\omega}{2\alpha},
		\label{eq:pt_exponents}
	\end{equation}
	for outgoing modes at both boundaries \footnote{In this example, we use the perspective of an observer located at $r_*^0$.} and substituting into the differential
	equation, we find that $\chi(\xi)$ satisfies the standard hypergeometric equation
	\begin{equation}
		\xi(1-\xi)\frac{d^2 \chi}{d\xi^2}
		+ [c - (a+b+1)\xi]\frac{d\chi}{d\xi} - ab\, \chi = 0,
		\label{eq:eq_pt_final}
	\end{equation}
	with parameters
	\begin{equation}
		a = \frac{1}{2} - \frac{i\omega}{\alpha}
		+ i \sqrt{\frac{V_0}{\alpha^2} - \frac{1}{4}},
		\quad
		b = \frac{1}{2} - \frac{i\omega}{\alpha}
		- i \sqrt{\frac{V_0}{\alpha^2} - \frac{1}{4}},
		\quad
		c = 1 - \frac{i\omega}{\alpha}.
		\label{eq:pt_abc}
	\end{equation}
	The radial functions are therefore given by~\cite{Berti:2009kk}
	\begin{equation}
		\begin{aligned}
			\Psi(\xi)
			={}&
			k_1\,\xi^{i\omega/(2\alpha)}
			(1-\xi)^{-i\omega/(2\alpha)}
			\,{}_2F_1(a-c+1,b-c+1,2-c;\xi)
			\\
			&+
			k_2\,\bigl[\xi(1-\xi)\bigr]^{-i\omega/(2\alpha)}
			\,{}_2F_1(a,b,c;\xi),
		\end{aligned}
		\label{eq:funcion_radial_pt}
	\end{equation}
	where $k_1$, $k_2$ are constants and ${}_2F_1(a,b,c;\xi)$ is the hypergeometric function.
	For $r_* \to -\infty$ ($\xi \to 0$), using the fact that ${}_2F_1(a,b,c;0)=1$, we obtain
	\begin{equation}
		\Psi(\xi)
		\sim
		k_1\,\xi^{i\omega/(2\alpha)}
		+
		k_2\,\xi^{-i\omega/(2\alpha)} .
		\label{eq:pt_horizon}
	\end{equation}
	Recalling that $\xi \sim e^{2\alpha r_*}$, the first contribution corresponds to
	an ingoing wave while the second represents an outgoing one. Since the
	quasinormal frequencies demand a purely outgoing condition as $r_* \to -\infty$, we
	must impose $k_1 = 0$. The radial equation satisfying the boundary condition is
	therefore~\cite{Berti:2009kk}
	\begin{equation}
		\Psi(\xi)
		=
		k_2\,\bigl[\xi(1-\xi)\bigr]^{-i\omega/(2\alpha)}
		\,{}_2F_1(a,b,c;\xi).
		\label{ec_radial_pt}
	\end{equation}
	
	Analyzing the asymptotic behavior of the hypergeometric solutions near
	$\xi \to 1$ yields a linear combination of terms. Requiring that no ingoing
	component survives at infinity forces one of the coefficients of the solution to
	vanish, which leads to the discretization conditions~\cite{Berti:2009kk}
	\begin{equation}
		a = -n \quad \text{or} \quad b = -n, \qquad n = 0,1,2,\ldots
		\label{eq:pt_quantization}
	\end{equation}
	From this condition, we finally obtain the spectrum of QNFs~\cite{Berti:2009kk}
	\begin{equation}
		\omega = \pm \sqrt{V_0 - \frac{\alpha^2}{4}}
		- i\alpha\left(n + \frac{1}{2}\right),
		\qquad n = 0,1,2,\ldots
		\label{eq:pt_spectrum}
	\end{equation}
	in agreement with the result reported in~\cite{Ferrari:1984zz}.
	\subsection{Gravitational Perturbations of the Schwarzschild Black Hole} 
	
	The Schwarzschild solution is among the fundamental solutions of Einstein’s equations, describing a spherically symmetric spacetime with no rotation or electric charge. Perturbing this background gives rise to Schrödinger-like differential equations with the corresponding effective potential determined by the type of field being considered. The QNFs are then obtained by requiring purely ingoing waves at the event horizon and purely outgoing waves at spatial infinity. Throughout this work, we use natural
	units, $G=c=\hbar=1$, which simplifies the expressions considerably without loss
	of generality.
	
	The Schwarzschild metric in standard coordinates $(t,r,\theta,\phi)$ reads
	\cite{Cho:2011sf}
	\begin{equation}
		ds^2
		=
		-f(r)dt^2
		+ \frac{dr^2}{f(r)}
		+ r^2\left(d\theta^2 + \sin^2\theta\, d\phi^2\right),
		\label{eq:metrica_sch}
	\end{equation}
	where the metric function takes the form
	\begin{equation}
		f(r) = 1-\frac{2M}{r},
		\label{eq:f_sch}
	\end{equation}
	with $M$ the mass of the black hole and $r$ the radial coordinate. The event
	horizon lies at $r_H = 2M$, and the spacetime approaches Minkowski space
	asymptotically as $r \to \infty$.
	
	Regge and Wheeler~\cite{Regge:1957td} first studied the gravitational
		perturbations of the Schwarzschild black hole for axial perturbations (odd
	parity), and Zerilli~\cite{Zerilli:1970se} later treated the polar (even parity)
	case. These perturbations describe small deviations from the background metric,
	so we may write
	\begin{equation}
		g_{\mu\nu}(x) = g_{\mu\nu}^{(0)}(x) + h_{\mu\nu}(x),
		\label{eq:perturbacion_metrica}
	\end{equation}
	where $g_{\mu\nu}^{(0)}$ denotes the unperturbed Schwarzschild metric
	\eqref{eq:metrica_sch} and $h_{\mu\nu}$ a small perturbation of the metric
	tensor.
	
	Given the spherical symmetry of the background spacetime, the perturbation $h_{\mu\nu}$ can be conveniently expanded in tensor spherical harmonics. By imposing the Regge--Wheeler gauge condition and separating the variables, we find that the radial perturbation function $\psi_\ell(r)$ satisfies a Schrödinger-like equation of the form \eqref{ec_schro}. As noted above, the specific form of this equation is determined by the effective potential $V(r)$. For axial perturbations in the Regge--Wheeler formalism, the effective potential is given by~\cite{Berti:2009kk}
	\begin{equation}
		V_{\mathrm{odd}}(r)
		=
		f(r)\left[\frac{\ell(\ell+1)}{r^2} - \frac{6M}{r^3}\right],
		\label{eq:RW_potential}
	\end{equation}
	where $f(r)$ is the metric function of Equation~\eqref{eq:f_sch} and $\ell$ is the
	multipole number of the perturbation. For the Schwarzschild black hole, we also introduce the tortoise coordinate
	$r_*$~through
	\begin{equation}
		\frac{dr_* }{dr}= \frac{1}{f(r)},
		\label{eq:tortoise_sch}
	\end{equation}
	which transforms the radial domain into a form convenient for the study of
	QNFs.
	
	Taking into account the previous facts, the radial part for the gravitational perturbations satisfies~\cite{Cho:2011sf}
	\begin{equation}
		\frac{d^2\psi}{d\xi^2}
		+ \frac{1-3\xi}{\xi(1-\xi)}\frac{d\psi}{d\xi}
		+ \left[
		\frac{4M^2\omega^2}{\xi^2(1-\xi)^4}
		- \frac{\ell(\ell+1)}{\xi(1-\xi)^2}
		+ \frac{3}{\xi(1-\xi)}
		\right]\psi = 0,
		\label{eq:radial_schwarzschild}
	\end{equation}
	where $\ell$ is the multipole number and we define the compactified coordinate on the interval $[0,1]$ by
	\begin{equation}
		\xi = 1-\frac{2M}{r}.
		\label{eq:xi_sch}
	\end{equation}
	We incorporate the quasinormal boundary conditions \eqref{eq:ingoing} and
	\eqref{eq:outgoing} directly into an ansatz of the form~\cite{Cho:2011sf}
	\begin{equation}
		\psi_\ell(\xi)
		=
		\xi^{-2iM\omega}
		(1-\xi)^{-2iM\omega}
		e^{\frac{2iM\omega}{1-\xi}}
		\chi(\xi).
		\label{eq:ansatz_qnm}
	\end{equation}
	Substituting this ansatz into the radial equation
	\eqref{eq:radial_schwarzschild} yields the differential equation for $\chi(\xi)$~\cite{Cho:2011sf}
	\begin{equation}
		\xi(1-\xi)^2 \chi''(\xi)
		- \Lambda_0(\xi)\chi'(\xi)
		- S_0(\xi)\chi(\xi)
		= 0,
		\label{eq:qnm_chi}
	\end{equation}
	with
	\begin{equation}
		\Lambda_0(\xi)
		=
		4Mi\omega\left(2\xi^2 - 4\xi + 1\right)
		- (1-3\xi)(1-\xi),
		\label{eq:Lambda0_sch}
	\end{equation}
	and
	\begin{equation}
		S_0(\xi)
		=
		16M^2\omega^2(\xi-2)
		- 8Mi\omega(1-\xi)
		+ \ell(\ell+1)
		+ (1-s^2)(1-\xi).
		\label{eq:S0_sch}
	\end{equation}

	\subsection{Klein--Gordon Field in the DRBTZ Black Hole}
	\label{sec:drbtz}
	The dimensionally reduced BTZ black hole arises from the dimensional
	reduction of the rotating three-dimensional BTZ solution proposed by Achucarro
	and Ortiz~\cite{Achucarro:1993fd}. In contrast to the BTZ black hole, the QNFs of the DRBTZ must be calculated numerically since we do not know analytical expressions for them. We include it because its asymptotic
	structure differs from that of the two preceding systems and because its QNFs are purely imaginary, which reduces the search to a
	single dimension of the complex plane~\cite{Cordero:2012je}. Its line element reads
	\begin{equation}
		ds^2 = -g(r)\,dt^2 + \frac{dr^2}{g(r)},
		\qquad
		g(r) = \frac{(r^2-r_+^2)(r^2-r_-^2)}{L^2 r^2},
		\label{eq:metrica_drbtz}
	\end{equation}
	with dilaton field $\phi = r$, where $r_+$ and $r_-$ denote the radii of the
	event and inner horizons. These relate to the mass and angular momentum of the
	parent BTZ solution through~\cite{Gutierrez-Davila:2022cna}
	\begin{equation}
		M = \frac{r_+^2+r_-^2}{L^2},
		\qquad
		J = \frac{2r_+r_-}{L},
		\label{eq:MJ_drbtz}
	\end{equation}
	and in what follows, we set $L=1$ and assume $r_+ > r_-$. Taking $r_-=0$ recovers
	the Jackiw--Teitelboim black hole, whose quasinormal spectrum is known
	analytically.
	
	For a two-dimensional spacetime of the form \eqref{eq:metrica_drbtz}, the
	minimally coupled Klein--Gordon equation $(\Box - m^2)\Phi = 0$ reduces, upon
	writing $\Phi = R(r)e^{-i\omega t}$, to a Schr\"odinger-like equation of the
	form \eqref{ec_schro} with effective potential~\cite{Lopez-Ortega:2011ysu}
	\begin{equation}
		V = m^2 g .
		\label{eq:V_drbtz}
	\end{equation}
	The potential goes to zero at the horizon, diverges as $r \to \infty$, and the quasinormal
	boundary conditions accordingly require the perturbation to be purely ingoing at
	the event horizon and to vanish at the asymptotic region.
	Introducing the compactified variable
	\begin{equation}
		\xi = \frac{r^2-r_+^2}{r^2-r_-^2},
		\label{eq:xi_drbtz}
	\end{equation}
	the radial equation takes the form~\cite{Cordero:2012je}
	\begin{equation}
		\xi(1-\xi)\frac{d^2R}{d\xi^2}
		+ \left[1-\xi-\frac{r_+^2-r_-^2}{2}\,
		\frac{\xi}{r_+^2-\xi r_-^2}\right]\frac{dR}{d\xi}
		+ \left[\frac{\alpha}{\xi}+\gamma+\frac{\beta}{1-\xi}\right]R = 0,
		\label{eq:radial_drbtz}
	\end{equation}
	where
	\begin{equation}
		\alpha = \frac{\omega^2 r_+^2}{4(r_+^2-r_-^2)^2},
		\qquad
		\gamma = -\frac{\omega^2 r_-^2}{4(r_+^2-r_-^2)^2},
		\qquad
		\beta = -\frac{m^2}{4} .
		\label{eq:abg_drbtz}
	\end{equation}
	We impose the boundary conditions into the radial function by writing~\cite{Gutierrez-Davila:2022cna}
	\begin{equation}
		R(\xi) = \xi^{-i\alpha^{1/2}}
		(1-\xi)^{\frac{1}{4}\left(1+\sqrt{1+4m^2}\right)}\chi(\xi),
		\label{eq:ansatz_drbtz}
	\end{equation}
	so that the regular part $\chi(\xi)$ satisfies
	\begin{equation}
		\frac{d^2\chi}{d\xi^2}
		= \lambda_0(\xi)\frac{d\chi}{d\xi} + s_0(\xi)\chi ,
		\label{eq:chi_drbtz}
	\end{equation}
	with~\cite{Gutierrez-Davila:2022cna}
	\begin{align}
		\lambda_0(\xi)
		&= \frac{2B+Cr_-^2/r_+^2}{1-\xi}
		+ \frac{C(r_-^2/r_+^2)^2\xi}{(1-\xi)(1-\xi r_-^2/r_+^2)}
		- \frac{2A+1}{\xi},
		\label{eq:lambda0_drbtz}
		\\[2mm]
		s_0(\xi)
		&= \frac{ACr_-^2/r_+^2}{\xi(1-\xi)(1-\xi r_-^2/r_+^2)}
		+ \frac{B(r_-^2/r_+^2)}{2(1-\xi)^2}
		- \frac{BC(r_-^2/r_+^2)^2\xi}{(1-\xi)^2(1-\xi r_-^2/r_+^2)}
		\nonumber \\
		&\quad
		- \frac{\alpha+\gamma+\beta-B(2A+1)}{\xi(1-\xi)},
		\label{eq:s0_drbtz}
	\end{align}
	and the constants are equal to
	\begin{equation}
		A = -i\alpha^{1/2},
		\qquad
		B = \frac{1}{4}\left(1+\sqrt{1+4m^2}\right),
		\qquad
		C = \frac{r_+^2-r_-^2}{2r_-^2} .
		\label{eq:ABC_drbtz}
	\end{equation}
	
	The radial equations of this system admit no closed-form solution, so we compare
	our results against the numerical values given in~\cite{Gutierrez-Davila:2022cna} and obtained with the asymptotic iteration method (AIM).

\section{PINNs Applied to Quasinormal Frequencies}\label{sec:background}

The eigenvalue formulation described in Section~\ref{sec:pinns} carries over
directly to the computation of QNFs. Cornell {et~al.} ~\cite{Cornell:2022enn} first made this connection, adopting an
unsupervised scheme and applying it to perturbations of the four-dimensional
Schwarzschild black hole for several field types. Their loss function reads
\begin{equation}
	\mathcal{L}
	= w_{\mathrm{PDE}}\mathcal{L}_{\mathrm{PDE}}
	+ w_{\mathrm{nontriv}}\mathcal{L}_{\mathrm{nontriv}},
	\label{eq:loss_traditional}
\end{equation}
where the second term prevents the network from converging to the trivial
solution and takes the form~\cite{Cornell:2022enn}
\begin{equation}
	\mathcal{L}_{\mathrm{nontriv}}
	= \frac{1}{|\mathcal{T}|} \sum_{\xi \in \mathcal{T}} \frac{1}{|\Psi(\xi)|^{2}},
	\label{eq:nontriv}
\end{equation}
where $\mathcal{T}$ denotes the set of collocation points in the interval of interest.
This term makes the work that normalization and orthogonality perform in the
Hermitian problems of Section~\ref{sec:pinns}. Since neither of those constraints
is available for QNFs, it becomes the only mechanism keeping the optimization
away from $\Psi \equiv 0$, and consequently, it is indispensable. As we discuss
below, it also introduces the central limitation of the approach.

The authors of~\cite{Cornell:2022enn} report errors below $0.001\%$ for the near-extremal
Schwarzschild-de Sitter black hole, where an exact analytic solution exists, and
errors below $0.01\%$ for the asymptotically flat black hole when compared against
Leaver's continued fraction method~\cite{Leaver:1985ax} and the sixth-order WKB
approximation~\cite{Konoplya:2003ii}. Their hyperparameter search indicates that the most consistent
results follow from roughly $150$ training points, $20$~neurons per layer and
200,000 training epochs, with training times between $5$ and $10$ min per
mode. They conclude that PINNs reproduce QNFs with an accuracy comparable to
that of established methods but at a considerably higher computational cost.

The same study also considers an optional seed term,
\begin{equation}
	\mathcal{L}_{\mathrm{seed}}
	= \frac{1}{|\mathcal{T}|}\sum_{\xi\in \mathcal{T}}
	\left| \hat{\omega} - \omega_{\mathrm{seed}} \right|^2 ,
	\label{eq:seed}
\end{equation}
which penalizes the difference between the frequency estimated by the network and a prescribed approximate frequency $\omega_{\mathrm{seed}}$. This term guides the
optimization toward a specific frequency among the possible solutions of the
differential equation, which proves useful when several minima associated with
different QNFs coexist. The strategy carries an important caveat, however: the
seed value must lie sufficiently close to the exact frequency for the training
to converge, so the method requires approximate prior knowledge of the solution
and partially sacrifices the unsupervised character of the approach.

Luna {et~al.}~\cite{Luna:2022rql} subsequently addressed the Teukolsky
equation for Kerr black holes with spin $a \in [0,\,0.4999]$, extending the
earlier work beyond the static case. They improve the architecture by using two
independent networks, $\mathcal{N}_\mathcal{F}$ and $\mathcal{N}_\mathcal{G}$, which approximate the
radial and angular solutions of the separated equations. To enforce normalization conditions, the authors of Ref. \cite{Luna:2022rql} adopt the hard constraint introduced in Section~\ref{sec:pinns},
\begin{equation}
	\mathcal{F}(x) = \bigl(e^{x-1}-1\bigr)\,\mathcal{N}_\mathcal{F}(x)+1 ,
	\qquad
	\mathcal{G}(u) = \bigl(e^{u+1}-1\bigr)\,\mathcal{N}_\mathcal{G}(u)+1 ,
	\label{eq:hard_enforcement}
\end{equation}
which guarantees $\mathcal{F}(1)=1$ and $\mathcal{G}(-1)=1$ exactly---independently of the network
parameters. This construction accelerates convergence substantially by removing
the need for a dedicated boundary term in the loss function.

A different route appears in Ref.~\cite{Cornell:2024azz}, where the authors adopt a
supervised approach and train the network on labeled data obtained from Leaver's
continued fraction method~\cite{Leaver:1985ax}. These
data consist of roughly $10^3$ points of the radial and angular eigenfunctions, which are 
computed for each overtone number $n$ and several values of the spin $a$. Including
a labeled-data term $\mathcal{L}_{\mathrm{data}}$ in the loss function anchors
the convergence of the network to a specific mode of the spectrum, which
overcomes the limitation of the unsupervised approach and yields results for the fundamental mode and the first overtone for both Schwarzschild and Kerr black holes, with $a \in [0,\,0.5)$. The accuracy of the method nevertheless remains
bounded by that of the input data, so the errors inherent to the reference
method propagate into the frequencies the PINN produces. Other approaches and some examples of these problems can be found in Refs.~\cite{Luna:2022rql,AitHaddou:2023,Patel:2024,Cornell:2024azz,Luna:2024spo,Lobos:2025}.

Only a handful of problems admit an analytic expression for the QNFs, so most
calculations rely on numerical methods, among which Leaver's continued fraction
method~\cite{Leaver:1985ax}, the Horowitz--Hubeny method~\cite{Horowitz:1999jd}
and the AIM~\cite{Cho:2011sf} stand out. Each of these
establishes its own criterion for verifying that a computed value corresponds to
a genuine quasinormal frequency rather than to a spurious mode. Up to this
point, PINN-based approaches lacked a systematic criterion of this kind.

Luna {et~al.}~\cite{Luna:2024spo} address this gap. They follow the general
scheme of the earlier works but introduce an explicit validation criterion based
on the final value of the loss function, taking a mode to be reliable when
$\mathcal{L} < 0.1$, which is a threshold they determine empirically by comparison with
known reference solutions. The loss function thus stops being merely an
optimization tool and becomes an indicator of the physical validity of the mode
as well. Although that work tackles a considerably harder problem, it implements
the PINN without major structural modifications, which illustrates one of the
central advantages of the method: it adapts to modified gravity theories where
classical methods require a specific reimplementation for each new theory. The
limitation of the previous works persists, however, since the authors report
only the fundamental mode $n=0$.

A consistent picture emerges from this review. The non-triviality term is
	indispensable for stable convergence, but it also dominates the loss function
	and systematically favors the fundamental mode, which consequently forms a deep
	attractor of the optimization~dynamics. 
\\
\\
\textit{Our Earlier Attempts with Conventional PINNs}
\\

We first applied the conventional PINN approach to the fundamental quasinormal
frequency of the Schwarzschild black hole, following the scheme of Ref.
\cite{Cornell:2022enn}, training a network to approximate the radial function
and the complex frequency simultaneously. Ten independent runs driven by the
differential equation alone converged to low residuals but to a different
frequency in each case, which confirmed that this term is insufficient on its
own and led us to include the non-triviality term to stabilize the convergence
toward the fundamental mode. We then turned to the central problem of this work: 
the computation of excited modes.

Our first strategy penalized the similarity between the candidate solution and
the fundamental mode already found through an overlap term
$\mathcal{L}_{\mathrm{sim}}$ combined with neighborhood and exclusion ratios
intended to delimit a distinct region of the solution space. This produced a
large dispersion across runs and failed to confine the search to a single
excited mode. It also required prior knowledge of every preceding mode, which
made the procedure inherently sequential and computationally expensive. We next
adapted the term $\mathcal{L}_{\mathrm{drive}}$~\cite{Jin:2022cad}, originally formulated for
Hermitian problems, so that it acts on the imaginary part of $\omega$ rather
than on a real eigenvalue, since complex frequencies lack the ordering available in the Hermitian case. This provided a more systematic
mechanism for displacing the search toward more strongly damped modes, but it
remained an intermediate solution. We finally introduced
$\mathcal{L}_{\mathrm{excite}}$, built from the derivative of the radial
function so as to favor oscillatory solutions, after validating the underlying
hypothesis on test functions. Combining this term with three sigmoid
barriers acting directly on the components of $\omega$, together with a
three-phase weight schedule, we recovered the first excited mode.

None of these strategies extended beyond that point in a reproducible way, and
the reason they share is instructive. Every one of them acts either on the value
of $\omega$ or on the shape of the loss landscape, blocking regions of the
complex plane or displacing the optimizer away from frequencies already found.
None of them promotes the functional structure that distinguishes an excited
mode from the fundamental one. The information that separates a given overtone
from the rest resides not only in its frequency but also in the form of the
associated radial function, and our network representation carries no such
information: a sufficiently expressive network must approximate the fundamental mode
and any overtone equally well. This observation is what led us to change the
representation of the solution rather than continue modifying the loss function.

\section{Spectral PINNs}
\label{sec:pinn}

\subsection{Motivation: The Structure of the Regular Part}

The works reviewed above share a common strategy: they reshape the optimization
landscape by adding ever more elaborate penalty terms to the loss function in
the hope of selecting a particular state among the possible solutions. We
pursued a different idea. Instead of modifying the landscape, we incorporate
additional information about the mathematical structure of the solution itself.

One aspect of the problem has gone undiscussed so far. The radial functions, also known as quasinormal modes (QNMs), associated with QNFs, are not arbitrary functions: the differential equation and
the boundary conditions constrain their form, and in many problems of interest, 
the regular part of the solution admits a polynomial representation or a
behavior closely related to one.

The P\"oschl--Teller potential makes this transparent. As
Equations~\eqref{eq:funcion_radial_pt} and \eqref{ec_radial_pt} show, the radial
solution separates into two clearly distinct contributions: the factors that
carry the asymptotic behavior and satisfy the boundary conditions, and the
regular part, which is described here by a hypergeometric function. Once we impose the
quantization condition \eqref{eq:pt_quantization} associated with the QNFs, that hypergeometric factor
reduces to a polynomial of finite degree. The radial function therefore carries
a polynomial structure whose complexity grows as we move to higher-order modes.
Retaining only the polynomial part of the solution, for the P\"oschl--Teller QNMs, the first six radial functions read
\begin{align}
	\chi_0(\xi) &= 1, \label{eq:y_0_pt} \\[2mm]
	\chi_1(\xi) &= 1 - 2\xi, \label{eq:y_1_pt} \\[2mm]
	\chi_2(\xi) &= 1
	- \left( \frac{14}{5} + \frac{2}{5}i \right)\xi
	+ \left( \frac{14}{5} + \frac{2}{5}i \right)\xi^{2},
	\label{eq:y_2_pt} \\[2mm]
	\chi_3(\xi) &= 1
	- \left( \frac{48}{13} + \frac{6}{13}i \right)\xi
	+ \left( \frac{66}{13} + \frac{18}{13}i \right)\xi^{2}
	- \left( \frac{44}{13} + \frac{12}{13}i \right)\xi^{3},
	\label{eq:y_3_pt} \\[2mm]
	\chi_4(\xi) &= 1
	- \left( \frac{116}{25} + \frac{12}{25}i \right)\xi
	+ \left( \frac{2748}{325} + \frac{636}{325}i \right)\xi^{2}
	- \left( \frac{496}{65} + \frac{192}{65}i \right)\xi^{3}
	\nonumber \\
	&\quad
	+ \left( \frac{248}{65} + \frac{96}{65}i \right)\xi^{4},
	\label{eq:y_4_pt} \\[2mm]
	\chi_5(\xi) &= 1
	- \left( \frac{230}{41} + \frac{20}{41}i \right)\xi
	+ \left( \frac{2644}{205} + \frac{508}{205}i \right)\xi^{2}
	- \left( \frac{3176}{205} + \frac{1032}{205}i \right)\xi^{3}
	\nonumber \\
	&\quad
	+ \left( \frac{424}{41} + \frac{208}{41}i \right)\xi^{4}
	- \left( \frac{848}{205} + \frac{416}{205}i \right)\xi^{5}.
	\label{eq:y_5_pt}
\end{align}
The degree of the polynomial tracks the mode number directly. This observation
is what motivates the method we study: the information that identifies an
excited mode resides not only in the quasinormal frequency but in the
functional structure of the radial solution itself. This behavior need not hold
exactly in every system we study, but the pattern is clear enough in the
P\"oschl--Teller case to justify a change of strategy.

Replacing the neural representation by a spectral one is not a new idea. Pombo
and Pizzuti~\cite{Pombo:2025urp} introduced it for the quasinormal problem,
expanding the unknown field in Chebyshev polynomials and optimizing the
resulting coefficients with a version of Adam adapted to complex variables~\cite{Pombo:2025urp}, and
they showed that this reduces the number of trainable parameters by orders of
magnitude while improving the numerical stability. Their calculation addresses the
fundamental mode. What the observation above suggests is that the same
representation carries information that the earlier formulations could not exploit:
if the degree of the expansion reflects the order of the mode, then the degree of the polynomial 
becomes a handle on which mode the optimization converges to. The remainder of
this section develops the ingredients needed to use this approach to the~problem.

\subsection{Spectral Ansatz}

We abandon the conventional PINN architecture, in which a network parameterized
by weights and biases represents the solution, and replace it by a spectral
representation whose trainable parameters are the coefficients of a polynomial
expansion and the frequency. The problem stops being that of fitting an arbitrary function and
becomes that of determining the coefficients which best satisfy the differential
equation and the physical conditions of the system. We approximate the regular
part by a complex polynomial expansion so that both the real and the imaginary
parts of the solution follow from trainable coefficients
\begin{equation}
	p(\xi) = \sum_{k=0}^{p} \left(a_k + i\,b_k\right)\xi^{k}.
	\label{eq:ansatz_polinomial}
\end{equation}

This representation changes the set of trainable parameters radically. A
conventional PINN optimizes thousands of weights and biases distributed across
several hidden layers, whereas here, the only free parameters are the
coefficients of the polynomial and the quasinormal frequency,
\begin{equation}
	\boldsymbol{\theta} = \left\{a_k,\, b_k,\, \omega\right\},
	\qquad k = 0,\ldots,p,
	\label{eq:params_spectral}
\end{equation}
this means that the spectral PINN computes both the polynomial coefficients and the quasinormal frequency \(\omega\).
For an expansion of degree $p$, the total number of trainable parameters is
$2(p+1)+2$, where the first group corresponds to the real and imaginary
coefficients of the polynomial and the remaining two to the components of
$\omega$. A network with several hidden layers may contain thousands of
parameters; the spectral PINN approach requires only a few tens of them even for
comparatively high modes. Beyond the reduction in cost, this representation
encodes explicit information about the expected structure of the solution and
restricts the search to a family of functions compatible with the problem at
hand.

Approximating the solution by the polynomial part alone is not sufficient,
however. The proposed function must also respect the boundary conditions already
built into the original parameterization, so introducing the polynomial must not
disturb the asymptotic behavior that the boundary factors impose. We therefore
write the regular part as
\begin{equation}
	\chi(\xi) = 1 + \mathcal{G}(\xi)\, p(\xi),
	\label{eq:parametrizacion_pinn_spec}
\end{equation}
where $\mathcal{G}(\xi)$ is an auxiliary function chosen to preserve the boundary
conditions and its form depends on the problem. The boundary condition then holds
exactly whatever values the coefficients take during training, which shrinks the
search space further and guarantees that every function the optimizer explores
belongs to the admissible class.

Pombo and Pizzuti~\cite{Pombo:2025urp} developed a conceptually similar strategy
for problems whose eigenvalues are complex numbers, and after extensive numerical testing, we
adopted two elements from their work. The first is HAdamD, a version of the Adam 
optimizer~\cite{Kingma:2014vow} adapted to complex variables, which handles both the complex
coefficients and the frequency $\omega$ naturally. The second is the replacement
of the standard monomial basis by Chebyshev polynomials, which is a choice grounded in
the numerical stability of that family relative to monomial bases and in its
widespread use in pseudospectral methods~\cite{Boyd2000}. Following the polynomial expansion introduced in Ref.~\cite{Pombo:2025urp}, the ansatz we adopt reads
\begin{equation}
	p(\xi) = \sum_{k=0}^{p} A_k\, T_k(\xi),
	\qquad A_k = a_k + i\,b_k ,
	\label{eq:ansatz_cheby}
\end{equation}
where $T_k$ represents the Chebyshev polynomial of the first kind with degree $k$.

\subsection{Anticollapse Term}

The spectral PINN method described so far recovers the fundamental mode without
difficulty. As with conventional PINNs, minimizing the residual of the
differential equation alone drives the optimizer toward the ground state, which
raises the question of how to prevent the search for higher modes from collapsing
back onto solutions already found.

We address this with an \textit{anticollapse} term whose purpose is to prevent the polynomial associated with an excited mode from effectively reducing to one of lower order. Physically, this amounts to preventing the solution from losing the
complexity it needs to represent an excited state; numerically, it prevents the
coefficients of the highest-degree terms from becoming negligible during
training. We penalize the last $K = \lceil (p+1)/2 \rceil$ Chebyshev
coefficients through an inverted Gaussian with weights that increase toward the
highest-degree coefficient $A_p$,
\begin{equation}
	\mathcal{L}_{ac} = \frac{1}{K}\sum_{k=k_{\min}}^{p} v_k\,
	e^{-|A_k|^{2}/\sigma^{2}},
	\qquad
	v_k = \frac{k-k_{\min}+1}{K},
	\qquad
	\sigma = \sigma_0\sqrt{K},
	\label{eq:lac}
\end{equation}
where $k_{\min} = p+1-K$ and $\sigma_0$ is a base scale. As $|A_k|\to 0$, the
exponential tends to unity and the penalty grows, while coefficients of
appreciable magnitude contribute negligibly. The scaling $\sigma \propto
\sqrt{K}$ keeps the penalty effective as the number of protected coefficients grows, and the increasing weights $v_k$ reflect that $A_p$ is the most representative indicator of the order of the mode.

\subsection{Spectral Barriers}

Once we have identified a set of QNFs, we try to avoid the optimizer returning to
them using differentiable barriers that act directly on the components of
$\omega$. Yoo {et~al.}~\cite{Yoo:2025} introduced this mechanism for
structural eigenvalue problems, where the eigenvalues are real; adapting it to
complex frequencies requires three separate terms. Writing
$\sigma(x) = (1+e^{-x})^{-1}$, $\omega_R = \mathrm{Re}(\omega)$ and
$\omega_I = \mathrm{Im}(\omega)$, these are~\cite{Yoo:2025}
\begin{align}
	\mathcal{L}_{c}^{\mathrm{upper}}
	&= 1 - \sigma\!\left[k_1\left(c-\omega_I\right)\right],
	\label{eq:upper} \\
	\mathcal{L}_{c}^{\mathrm{lower}}
	&= \sigma\!\left[k_2\left(l_b-\omega_I\right)\right],
	\label{eq:lower} \\
	\mathcal{L}_{\mathrm{Re}}
	&= \sigma\!\left[k_3\left(\omega_{\min}-\omega_R\right)\right].
	\label{eq:re}
\end{align}
The upper barrier sits at $c$ and blocks the region containing the modes already
found with $k_1$ controlling the steepness of the transition between the
penalized and the allowed regions. On its own, it would let the optimizer push
$\omega_I$ indefinitely toward more negative values, so the lower barrier at
$l_b$ produces a growing penalty when $\omega_I$ moves too far from the region
where we expect the excited mode. The two together define a search window in the
complex plane. For the sake of simplicity, we search QNFs with a positive real part; hence, the third term discards some solutions by penalizing those whose real part is a negative value. 
The complete loss function is therefore
\begin{equation}
	\mathcal{L}
	=
	w_{\mathrm{PDE}}\mathcal{L}_{\mathrm{PDE}}
	+ w_{\mathrm{ac}}\mathcal{L}_{\mathrm{ac}}
	+ w_{\mathrm{upper}}\mathcal{L}_{c}^{\mathrm{upper}}
	+ w_{\mathrm{lower}}\mathcal{L}_{c}^{\mathrm{lower}}
	+ w_{\mathrm{Re}}\mathcal{L}_{\mathrm{Re}} ,
	\label{eq:perdida_base_poli}
\end{equation}
where $\mathcal{L}_{\mathrm{PDE}}$ is the residual of the differential equation.
This serves as the common baseline for the three systems, and we introduce
system-specific modifications where necessary. An ablation study examining the effects of spectral barriers and the anticollapse term is presented in Appendix~\ref{app:ablation}.

\subsection{Weight Scheduling}

We do not hold the weights of Equation~\eqref{eq:perdida_base_poli} fixed during
training, we use a strategy with three phases, the auxiliary terms guide the search in the early stages, and their
influence decreases progressively until the differential equation alone governs
the final refinement of the frequency. Table \ref{tab:calendarizacion_cheby}
summarizes the three phases.

\begin{table}[htbp]
	\centering
	\caption{Phases of the scheduling strategy used during spectral training.}
	\label{tab:calendarizacion_cheby}
	\renewcommand{\arraystretch}{1.3}
	\begin{tabular}{ccc}
		\toprule
		\textbf{Phase} & \textbf{Fraction} & \textbf{Description} \\
		\midrule
		
		Guidance & $0{-}40\%$ &
		\parbox[c]{0.65\linewidth}{
			The auxiliary terms act at full strength.
			The sigmoid barriers and the anticollapse term
			$\mathcal{L}_{ac}$ guide the search toward the
			expected region of the excited mode in the
			complex plane.
		} \\
		
		\midrule
		
		Transition & $40\%{-}70\%$ &
		\parbox[c]{0.65\linewidth}{
			The weight of $\mathcal{L}_{ac}$ decays
			exponentially and the barriers decrease gradually,
			retaining a small residual value. The constraint
			on $\mathrm{Re}(\omega)$ relaxes linearly from
			$60\%$ of training onward.
		} \\
		
		\midrule
		
		Pure PDE & $70\%{-}100\%$ &
		\parbox[c]{0.65\linewidth}{
			All auxiliary terms switch off and only the loss
			associated with the differential equation remains.
			This stage performs the final refinement of the
			frequency without interference from external
			regularizers.
		} \\
		
		\bottomrule
	\end{tabular}
\end{table}
The last phase matters for the interpretation of our results: the frequencies we
report come from a loss function containing no term that encodes prior knowledge
of the spectrum.

\subsection{Hybrid Optimization}

We train in two stages with complementary algorithms, using HAdamD during the
initial phase and switching to L-BFGS~\cite{Rafati:2018} in the later stage. The motivation lies
in the character of each method. HAdamD has optimization dynamics better suited
to the initial exploration of the loss surface: it lets the trainable parameters
explore different regions of the search space and avoids premature convergence
to undesired local minima. Once the optimizer has located a promising region,
L-BFGS takes over and exploits approximate second-order information to refine
the solution more precisely. In practice, HAdamD acts as the explorer and L-BFGS
as the refiner, and combining them yields faster and more stable convergence
than either optimizer achieves on its own.

\section{Methodology and Code Implementation}
\label{sec:metho_code}
The method represents the regularized radial function using a finite expansion in first-kind Chebyshev polynomials. Unlike a conventional multilayer neural network, the optimization is performed over a reduced set of spectral coefficients and the complex quasinormal frequency, as shown in \eqref{eq:params_spectral}. This representation allows the approximation order and the number of trainable parameters to be controlled directly.

For the Pöschl--Teller potential, the regularized function is represented as
\begin{equation}
	\chi(\xi)=1+\sum_{k=0}^{p}A_kT_k(2\xi-1).
\end{equation}
In this system, the boundary condition $\chi(0)=1$ is imposed through an algebraic constraint on the spectral coefficients without introducing an explicit auxiliary function to enforce it. Indeed, since $T_k(-1)=(-1)^k$, this condition requires
\begin{equation}
	\label{eq:A_0}
	\sum_{k=0}^{p}A_k(-1)^k=0.
\end{equation}
Consequently, the zeroth-order coefficient is determined by the remaining coefficients:
\begin{equation}
	A_0=\sum_{k=1}^{p}(-1)^{k+1}A_k.
\end{equation}
Thus, $A_0$ is not an independent trainable parameter; instead, it is computed from $A_1,\ldots,A_p$ whenever the function is evaluated. This construction reduces the number of independent coefficients involved in the optimization.

For the Schwarzschild and DRBTZ systems, the regularized radial function is represented using an exponential-mask parametrization:
\begin{equation}
	\chi(\xi)=1+(e^\xi-1)
	\sum_{k=0}^{p}A_kT_k(2\xi-1).
\end{equation}
In this parametrization, the complex coefficients $A_0,\ldots,A_p$ are independent trainable parameters. The factor $e^\xi-1$ ensures that the boundary condition $\chi(0)=1$ is satisfied exactly, while the remaining boundary conditions are incorporated according to the formulation of each system.

The choice of the auxiliary function is not unique. In particular, a linear mask,\linebreak   $\mathcal{G}(\xi)=\xi$, would also satisfy the normalization condition at the origin. The strict enforcement of boundary conditions through an appropriate parametrization has precedents in the literature on PINNs applied to black-hole QNFs~\cite{Luna:2022rql}. In this work, we adopt the exponential mask for the Schwarzschild and DRBTZ systems as a practical modeling choice, but we are studying some alternatives that will be reported in future work.

\subsection{Computational Procedure for Identifying Quasinormal Frequencies}
\label{sec:methodology}

The procedure for calculating QNFs using the spectral PINN method consists of several stages, from finding the differential equation to comparing the solutions obtained through independent runs. Although the overall procedure is common to the systems considered, the differential equation, its physical parameters, the boundary conditions, and some regularization terms depend on the perturbing field and the spacetime geometry under consideration.

\begin{enumerate}
	\item[1.] Formulation and implementation of the differential equation.
\end{enumerate}

The first step is to obtain the ordinary differential equation satisfied by the regularized radial function associated with the eigenvalue problem. This equation is derived from the corresponding perturbation equation and the physical boundary conditions imposed on the system. Once the equation for a particular system has been established, its residual \eqref{eq:loss_terms} is implemented in Python 3.12.9 
using automatic differentiation, allowing it to be evaluated during the training of the spectral neural network.

\begin{enumerate}
	\item[2.] Independent model runs.
\end{enumerate}

Once the differential equation has been implemented, the training program is executed with specified settings, including the number of independent runs. For example, setting $N_{\mathrm{runs}}=10$ results in ten training runs with different initializations of the trainable parameters. In each run, the spectral expansion coefficients and the QNFs are optimized according to the parametrization and loss function defined for the system.

\begin{enumerate}
	\item[3.] Storage of results.
\end{enumerate}

After the runs are completed, the program generates a results directory for each training run. Each directory contains numerical and graphical files that allow the resulting frequency, training evolution, and radial function to be examined. The generated files~include the following:

\begin{itemize}
	\item \texttt{QNM\_Values.txt}: stores the resulting quasinormal frequency, spectral coefficients, hyperparameters, regularization terms, polynomial representation used, and final loss value.
	
	\item \texttt{conv\_omega\_together.png}: shows the evolution of the real and imaginary parts of the quasinormal frequency over the training epochs.
	
	\item \texttt{diagnosis.txt}: contains diagnostic information and, when an analytical or reference solution is available, allows the numerical results to be compared against it.
	
	\item \texttt{loss\_all.png}: shows the evolution of the differential-equation loss and the auxiliary terms included in the loss function.
	
	\item \texttt{run\_data.pkl}: contains the numerical data recorded during training, including the evolution of the trainable parameters.
	
	\item \texttt{wavefunction.png}: displays the resulting radial function.
	
	\item \texttt{wavefunction\_density.png}: displays the modulus of the radial function.
\end{itemize}

These files make it possible to assess both the final result of each run and its behavior throughout the training. In particular, the numerical records facilitate the convergence analysis, while the radial-function plots allow the obtained solution to be inspected.

\begin{enumerate}
	\item[4.] Assessment of consistency across runs and selection of the quasinormal frequency.
\end{enumerate}

Once all independent runs have been completed, their results are collected in a summary file that allows the obtained QNFs to be compared and ranked according to the magnitude of the differential equation loss. When an analytical or reference solution is available, the errors in the real and imaginary parts of the frequency, as well as descriptive statistics of the results, are also included.

The QNF is selected by visually inspecting the summary, paying particular attention to the consistency of the frequencies obtained across different runs and the magnitude of their losses. It is considered favorable when several runs converge to approximately coincident values and exhibit small losses. For example, when the last four runs listed in the summary yield consistent frequencies and small residuals, this behavior is taken as empirical evidence of reproducibility. Among the solutions that satisfy these conditions, the one with the lowest differential equation loss is selected. Once a QNF has been identified, it is incorporated into the spectral barriers to prevent the method from converging to the same frequency again. The computational procedure described above is summarized in Algorithm~\ref{alg:spectral_pinn}.
\begin{algorithm}[H]
	\caption{Computational procedure of the spectral PINN method for calculating QNFs}
	\label{alg:spectral_pinn}
	\begin{algorithmic}[1]
		\Require Regularized differential equation, boundary conditions,
		spectral order $p$, number of runs $N_{\mathrm{runs}}$
		\Ensure Candidate quasinormal frequencies and diagnostic results
		
		\State Define the spectral basis
		\[
		T_k(2\xi-1), \qquad k=0,\ldots,p.
		\]
		
		\For{$r=1,\ldots,N_{\mathrm{runs}}$}
		\State Initialize the trainable parameters for the run $r$
		\State Define the spectral parametrization for the system
		\State Initialize the optimizer
		
		\For{each training epoch}
		\State Construct the regularized radial function $\chi(\xi)$
		\State Obtain the complex frequency $\omega$
		\State Evaluate the required derivatives using automatic differentiation
		\State Compute the differential-equation residual
		\State Evaluate the loss function and its auxiliary terms
		\State Update the trainable parameters using the optimizer
		\EndFor
		
		\State Evaluate and store the final frequency, spectral coefficients,
		loss, and diagnostic data
		\EndFor
		
		\State Collect the results from the independent runs
		\State Compare the obtained frequencies and differential equation losses
		\State Generate a summary of frequencies, losses, and diagnostics
		\State Visually inspect the consistency of the solutions
		\State Identify the candidate frequency according to the stated criterion
		\State \Return Selected frequency and diagnostic results
	\end{algorithmic}
\end{algorithm}

To illustrate the application of the proposed methodology for selecting the QNF, Table \ref{tab:schwarzschild_summary} presents the results obtained from ten independent runs of the spectral PINN for gravitational perturbations of a Schwarzschild black hole with $\ell=3$ and $M=1$, using a polynomial degree $p=6$. Interestingly, even in the absence of spectral barriers, the method was able to recover both the fundamental mode and the first overtone, although the latter was not the target mode of this experiment. Six runs converged to approximately the same frequency, $\omega \approx 0.599426-0.092708i$, corresponding to the fundamental QNF, with a differential equation loss of approximately $5.18\times10^{-7}$. Three additional runs converged toward the first overtone, while one run yielded a different frequency with a considerably larger residual. The agreement among the six independent runs, together with their small residuals, provides empirical evidence of numerical consistency. Therefore, the frequency $\omega \approx 0.599426-0.092708i$ was selected as the QNF for this experiment.

\begin{table}[htbp]
	\centering
	\caption{Summary of ten independent spectral PINN runs for the
		fundamental QNF of gravitational perturbations of a Schwarzschild
		black hole with $\ell=3$ and $M=1$, ordered by decreasing
		differential equation loss.}
	\label{tab:schwarzschild_summary}
	\setlength{\tabcolsep}{12pt}
	\renewcommand{\arraystretch}{1.3}
	\begin{tabular}{cccc}
		\toprule
		\textbf{Run} &
		$\boldsymbol{\omega^{\mathrm{PINN}}}$ &
		$\boldsymbol{\mathcal{L}_{\mathrm{PDE}}}$ &
		\textbf{Time (s)} \\
		\midrule
		2  & $0.513428-0.664827i$ & $4.11\times10^{-4}$ & 2.0 \\
		1  & $0.582383-0.281231i$ & $9.41\times10^{-6}$ & 1.7 \\
		6  & $0.582382-0.281231i$ & $9.41\times10^{-6}$ & 1.6 \\
		8  & $0.582382-0.281231i$ & $9.41\times10^{-6}$ & 1.6 \\
		3  & $0.599426-0.092708i$ & $5.18\times10^{-7}$ & 1.6 \\
		4  & $0.599426-0.092708i$ & $5.18\times10^{-7}$ & 1.5 \\
		5  & $0.599426-0.092708i$ & $5.18\times10^{-7}$ & 1.5 \\
		7  & $0.599426-0.092708i$ & $5.18\times10^{-7}$ & 1.5 \\
		9  & $0.599426-0.092708i$ & $5.18\times10^{-7}$ & 1.5 \\
		10 & $0.599426-0.092707i$ & $5.18\times10^{-7}$ & 1.5 \\
		\midrule
		\multicolumn{3}{r}{Total time} & 16.0 \\
		\bottomrule
	\end{tabular}
\end{table}

\section{Results}
\label{sec:results}

We now apply the spectral PINNs to the three test systems. All computations ran on a desktop machine with an Intel Core i9-14900KF
processor with $32$ GB of RAM. Every frequency we report follows
the validation protocol of Section~\ref{sec:metho_code}. For each mode, we perform ten independent runs, identify clusters of reproducible frequencies, and report the solution with the lowest differential equation residual among the consistent results. We compare against the analytic spectrum where it exists and against
the AIM or the Leaver method or the Horowitz--Hubeny method numerical results otherwise. For the three systems studied in this work, the frequencies we obtain coincide with those previously reported in the literature for every frequency that we accept as physically relevant.

Table \ref{tab:hyper} collects the settings common to the three systems. We did
not tune them per system: the same ranges cover every run reported below, and
the only quantity we vary deliberately is the degree $p$ of the expansion, which
we raise by one each time we search for the next mode. The number of training
epochs deserves particular attention. Between $500$ and $1000$ epochs suffice
here compared with the 200,000 reported for the conventional architectures mentioned in 
Section~\ref{sec:background}. The spectral representation has few enough parameters
that the optimization reaches its minimum quickly, and the hybrid scheme of
Section~\ref{sec:pinn} contributes as well, since L-BFGS refines the solution in far fewer iterations than a first-order method once HAdamD has located the right region.

\begin{table}[htbp]
	\centering
	\caption{Settings common to the three test systems.
		The expansion degree is the only quantity varied
		deliberately from mode to mode.}
	\label{tab:hyper}
	
	\small
	\setlength{\tabcolsep}{12pt}
	\renewcommand{\arraystretch}{1.3}
	\begin{tabular}{cc}
		\toprule
		\textbf{Setting} & \textbf{Value} \\
		\midrule
		
		Collocation points $N$
		& $100$--$200$ Chebyshev--Gauss--Lobatto (CGL) \\
		
		Training epochs
		& $500$--$1000$ \\
		
		Learning rate
		& $5\times10^{-3}$ \\
		
		Optimizers
		& HAdamD, switching to L-BFGS after $20$--$30\%$ of the epochs \\
		
		Loss weights
		& Three-phase schedule of Table
		\ref{tab:calendarizacion_cheby} \\
		
		Independent runs per mode
		& $10$ \\
		
		Expansion degree $p$
		& System dependent; reported per mode below \\
		
		\bottomrule
	\end{tabular}
\end{table}

The three systems examined in this work are selected for the following reasons. The Pöschl--Teller potential is one of the simplest problems for which both the QNFs and the corresponding radial functions can be calculated analytically. Therefore, it provides an ideal setting to test the implementation of the spectral PINN in a simple scenario and compare the obtained results with known analytical expressions for the QNFs and regular solutions. We also calculate the QNFs of the Schwarzschild black hole because it represents a benchmark problem for which many numerical methods have been tested. This allows us to evaluate the performance of the proposed method in a well-established benchmark in black hole perturbation theory. Finally, we study the QNFs of the DRBTZ black hole to investigate whether the method can be applied to asymptotically anti-de Sitter black-hole spacetimes and to assess its performance in this class of geometries.

\subsection{P\"oschl--Teller Potential}
\label{sec:res_pt}

Table \ref{tab:res_pt_all} collects the results for the first six excited modes
of the P\"oschl--Teller potential with $V_0=1/2$ and $\alpha=1$. The method reproduces the analytic frequencies exactly for the first modes.
Both the real and the imaginary parts fall within the reported numerical
precision with relative errors indistinguishable from zero and residuals of
order $10^{-10}$ to $10^{-11}$. The spectral PINN approach therefore does not merely
locate individual excited modes: it reconstructs the low-lying quasinormal
spectrum systematically. Each successive mode follows from the strategy of
Section~\ref{sec:metho_code}, raising the degree of the polynomial and adding barriers at
the frequencies already found, and this procedure avoids collapse onto lower
modes. Except for the second excited frequency ($n=2$), the training time grows
gradually with the degree, but every solution we report takes seconds to a few
minutes, which is well below the times required by the conventional PINN architectures
discussed in Section~\ref{sec:background}.

\begin{table}[htbp]
	\centering
	\caption{Spectral PINN results for the first six excited modes of the
		P\"oschl--Teller potential ($V_0=1/2$, $\alpha=1$). Best of ten
		independent runs per mode.}
	\label{tab:res_pt_all}
	
	\small
	\setlength{\tabcolsep}{10pt}
	\renewcommand{\arraystretch}{1.3}
	\begin{tabular}{cccccc}
		\toprule
		\textbf{Mode}
		& $\boldsymbol{\omega_n^{\mathrm{exact}}}$
		& $\boldsymbol{\omega_n^{\mathrm{PINN}}}$
		& $\boldsymbol{\mathcal{L}_{\mathrm{PDE}}}$
		& \textbf{\% Error Re/Im}
		& $\boldsymbol{t_{\mathrm{total}}}$ \textbf{(s)} \\
		\midrule
		
		$n=1$ & $0.5\!-\!1.5i$ & $0.500\!-\!1.500i$
		& $2.0938\!\times\!10^{-10}$ & $0.000/0.000$ & $27.5$ \\
		
		$n=2$ & $0.5\!-\!2.5i$ & $0.500\!-\!2.500i$
		& $1.2566\!\times\!10^{-10}$ & $0.000/0.000$ & $67.5$ \\
		
		$n=3$ & $0.5\!-\!3.5i$ & $0.500\!-\!3.500i$
		& $3.1450\!\times\!10^{-11}$ & $0.000/0.000$ & $39.2$ \\
		
		$n=4$ & $0.5\!-\!4.5i$ & $0.500\!-\!4.500i$
		& $1.8637\!\times\!10^{-11}$ & $0.000/0.000$ & $40.4$ \\
		
		$n=5$ & $0.5\!-\!5.5i$ & $0.500\!-\!5.500i$
		& $1.9711\!\times\!10^{-11}$ & $0.000/0.000$ & $50.3$ \\
		
		$n=6$ & $0.5\!-\!6.5i$ & $0.500\!-\!6.500i$
		& $2.6029\!\times\!10^{-11}$ & $0.000/0.000$ & $121.3$ \\
		
		\bottomrule
	\end{tabular}
\end{table}
The method also recovers the radial function---not only the QNF. For example, for the mode $n=2$, adding the constant term of the parametrization to the trained coefficients~yields
\begin{equation}
	\chi_2(\xi)=1-\left(\frac{14}{5}+\frac{2}{5}i\right)\xi+\left(\frac{14}{5}+\frac{2}{5}i\right)\xi^2,
\end{equation}
which coincides exactly with the analytical solution of Equation~(52). This exact agreement is possible because the analytical radial function for this mode is a quadratic polynomial, which can be represented exactly by a degree-2 Chebyshev expansion. In particular, the trained coefficients $A_0=-0.35-0.05i$, $A_1=0$, and $A_2=0.35+0.05i$ recover the corresponding polynomial coefficients under the parametrization $\chi_2(\xi)=1+\sum_{k=0}^{2}A_kT_k(2\xi-1)$. Note that these coefficients satisfy the expression \eqref{eq:A_0}. Thus, the analytical solution is not imposed a priori; rather, its polynomial structure is recovered through numerical optimization. Using two trainable complex coefficients beyond the frequency itself, the method reconstructs both the correct value of $\omega$ and the polynomial structure of the radial function. The trained coefficients are available for every mode reported in this work, and they coincide with the analytical ones, so the method returns the regular part of the radial function along with the frequency for the first modes.

The results also expose a limitation. Raising the mode number forces us to raise
the degree of the ansatz, which increases the number of spectral coefficients to
determine, and this fact complicates the optimization surface and makes convergence to the
correct frequency progressively harder. We read this as a manifestation of the
spectral bias of the parameterization. The method still reproduces excited modes, but the success rate falls as $n$ grows. For $n=6$, only a fraction of the
independent runs converges to the analytic frequency, while the remainder settle
on nearby solutions with substantially larger residuals, as Table \ref{tab:res_pt_n6} shows.

\begin{table}[H]
	\centering
	\caption{Spectral PINN results for the $n=6$ mode of the
		P\"oschl--Teller potential ($V_0=1/2$, $\alpha=1$; analytic value
		$\omega_6 = 0.5 - 6.5\,i$). Ten independent runs, which are
		ordered by decreasing residual.}
	\label{tab:res_pt_n6}
	
	\small
	\setlength{\tabcolsep}{10pt}
	\renewcommand{\arraystretch}{1.3}
	\begin{tabular}{ccccc}
		\toprule
		\textbf{Run}
		& $\boldsymbol{\omega_n^{\mathrm{PINN}}}$
		& $\boldsymbol{\mathcal{L}_{\mathrm{PDE}}}$
		& \textbf{\% Error Re/Im}
		& $\boldsymbol{t}$ \textbf{(s)} \\
		\midrule
		
		10 & $0.465\!-\!6.455i$ & $5.8614\!\times\!10^{-3}$
		& $6.950/0.693$ & $14.3$ \\
		
		5 & $0.443\!-\!6.013i$ & $4.5783\!\times\!10^{-4}$
		& $11.450/7.499$ & $7.4$ \\
		
		6 & $0.285\!-\!6.086i$ & $3.8468\!\times\!10^{-4}$
		& $43.038/6.367$ & $9.6$ \\
		
		8 & $0.377\!-\!6.287i$ & $2.6882\!\times\!10^{-4}$
		& $24.638/3.273$ & $11.5$ \\
		
		7 & $0.351\!-\!6.334i$ & $2.4585\!\times\!10^{-4}$
		& $29.787/2.550$ & $9.1$ \\
		
		3 & $0.464\!-\!6.506i$ & $5.5181\!\times\!10^{-5}$
		& $7.207/0.086$ & $10.3$ \\
		
		4 & $0.500\!-\!6.500i$ & $4.0166\!\times\!10^{-11}$
		& $0.000/0.000$ & $13.2$ \\
		
		9 & $0.500\!-\!6.500i$ & $3.7005\!\times\!10^{-11}$
		& $0.000/0.000$ & $11.2$ \\
		
		1 & $0.500\!-\!6.500i$ & $2.7974\!\times\!10^{-11}$
		& $0.000/0.000$ & $20.8$ \\
		
		2 & $0.500\!-\!6.500i$ & $2.6029\!\times\!10^{-11}$
		& $0.000/0.000$ & $13.9$ \\
		
		\midrule
		\multicolumn{4}{r}{Total time} & $121.3$ \\
		\bottomrule
	\end{tabular}
\end{table}

Table \ref{tab:res_pt_n6} illustrates why the multi-run protocol is essential for assessing the robustness and reproducibility of the proposed method. The four runs that reach the analytic frequency separate from the
rest by seven orders of magnitude in the residual, so the residual itself
discriminates cleanly between converged and unconverged runs in this system. To the best of our knowledge, previous applications of conventional PINNs to QNM calculations have not reported excited modes ($n\geq 1$) for the Pöschl–Teller potential.

\subsection{Schwarzschild Black Hole}
\label{sec:res_schw}
We now present the performance of the spectral PINNs in calculating the QNFs of the gravitational perturbations of a Schwarzschild black hole, considering $\ell=3$ and $M=1$. To assess the performance and reproducibility of the method, ten independent training runs are performed for each target QNF. Table \ref{tab:schwarzschild_summary}  summarizes the results obtained for the fundamental mode ($n=0$), including the recovered frequencies and their corresponding differential equation losses. 

We further investigate the recovery of the first overtone ($n=1$), for which the target QNF is $\omega_1=0.5826-0.2813i$. In this experiment, a spectral barrier associated with the fundamental mode is retained to prevent convergence toward the fundamental QNF. We increase the polynomial degree to $p=7$ while keeping the physical parameters and the remaining training configuration fixed. The results show that the target mode is recovered more consistently than in the previous experiment. Furthermore, the spectral PINN also recovers the second overtone ($n=2$) despite the presence of the barrier excluding the fundamental mode. Table \ref{tab:schwarzschild_omega1} summarizes the frequencies obtained from ten independent training runs and their corresponding differential equation losses.
\begin{table}[H]
	\centering
	\caption{Spectral PINN results for the first overtone ($n=1$)
		of gravitational perturbations of the Schwarzschild black
		hole ($\ell=3$ and $M=1$), using a polynomial degree $p=7$.
		Ten independent training runs are reported, which are
		ordered by decreasing differential equation loss.}
	\label{tab:schwarzschild_omega1}
	
	\small
	\setlength{\tabcolsep}{12pt}
	\renewcommand{\arraystretch}{1.3}
	\begin{tabular}{cccc}
		\toprule
		\textbf{Run}
		& $\boldsymbol{\omega^{\mathrm{PINN}}}$
		& $\boldsymbol{\mathcal{L}_{\mathrm{PDE}}}$
		& $\boldsymbol{t}$ \textbf{(s)} \\
		\midrule
		
		3  & $0.551271\!-\!0.481851i$ & $1.32\!\times\!10^{-5}$ & 3.6 \\
		5  & $0.551271\!-\!0.481851i$ & $1.32\!\times\!10^{-5}$ & 4.0 \\
		6  & $0.551271\!-\!0.481849i$ & $1.32\!\times\!10^{-5}$ & 3.7 \\
		8  & $0.551275\!-\!0.481852i$ & $1.32\!\times\!10^{-5}$ & 3.2 \\
		9  & $0.551271\!-\!0.481851i$ & $1.32\!\times\!10^{-5}$ & 3.3 \\
		10 & $0.551272\!-\!0.481850i$ & $1.32\!\times\!10^{-5}$ & 3.7 \\
		1  & $0.582580\!-\!0.281498i$ & $1.07\!\times\!10^{-6}$ & 3.7 \\
		2  & $0.582580\!-\!0.281498i$ & $1.07\!\times\!10^{-6}$ & 3.7 \\
		4  & $0.582580\!-\!0.281497i$ & $1.07\!\times\!10^{-6}$ & 3.7 \\
		7  & $0.582580\!-\!0.281497i$ & $1.07\!\times\!10^{-6}$ & 3.4 \\
		
		\midrule
		\multicolumn{3}{r}{Total time} & 36.0 \\
		\bottomrule
	\end{tabular}
\end{table}
We now increase the polynomial degree to $p=8$ while retaining the spectral barrier associated with the fundamental mode ($n=0$) and keeping the remaining physical and training parameters fixed. Under this configuration, the spectral PINN consistently recovers the second overtone ($n=2$) across all ten independent training runs. Moreover, the resulting frequencies exhibit improved agreement with the reference value, $\omega_2=0.5517-0.4791i$, clustering around $\omega\approx0.55283-0.47956i$, with a differential equation loss of approximately $1.39\times10^{-6}$. These results indicate that increasing the polynomial degree improves the accuracy and consistency of the recovered second overtone. Table \ref{tab:schwarzschild_omega2_p8} summarizes the results.

\begin{table}[htbp]
	\centering
	\caption{Spectral PINN results for the second overtone ($n=2$)
		of gravitational perturbations of a Schwarzschild black hole
		($\ell=3$ and $M=1$), using a polynomial degree $p=8$.
		The ten independent runs are ordered by decreasing real
		part of the frequency.}
	\label{tab:schwarzschild_omega2_p8}
	
	\small
	\setlength{\tabcolsep}{12pt}
	\renewcommand{\arraystretch}{1.3}
	\begin{tabular}{cccc}
		\toprule
		\textbf{Run}
		& $\boldsymbol{\omega^{\mathrm{PINN}}}$
		& $\boldsymbol{\mathcal{L}_{\mathrm{PDE}}}$
		& $\boldsymbol{t}$ \textbf{(s)} \\
		\midrule
		
		3  & $0.552843\!-\!0.479559i$ & $1.39\!\times\!10^{-6}$ & 5.9 \\
		6  & $0.552834\!-\!0.479561i$ & $1.39\!\times\!10^{-6}$ & 6.7 \\
		2  & $0.552833\!-\!0.479557i$ & $1.39\!\times\!10^{-6}$ & 5.6 \\
		8  & $0.552830\!-\!0.479558i$ & $1.39\!\times\!10^{-6}$ & 5.4 \\
		5  & $0.552823\!-\!0.479559i$ & $1.39\!\times\!10^{-6}$ & 6.5 \\
		9  & $0.552820\!-\!0.479557i$ & $1.39\!\times\!10^{-6}$ & 5.0 \\
		4  & $0.552819\!-\!0.479558i$ & $1.39\!\times\!10^{-6}$ & 5.1 \\
		1  & $0.552817\!-\!0.479556i$ & $1.39\!\times\!10^{-6}$ & 4.9 \\
		10 & $0.552817\!-\!0.479559i$ & $1.39\!\times\!10^{-6}$ & 5.7 \\
		7  & $0.552816\!-\!0.479558i$ & $1.39\!\times\!10^{-6}$ & 5.6 \\
		
		\midrule
		\multicolumn{3}{r}{Total time} & $56.4$ \\
		\bottomrule
	\end{tabular}
\end{table}

We further investigate the recovery of higher overtones by introducing an additional spectral barrier associated with the first overtone ($n=1$) while retaining the barrier for the fundamental mode ($n=0$). For this experiment, we also increase the polynomial degree to $p=9$, keeping the remaining physical and training parameters fixed. Although the target QNF is the second overtone, $\omega_2 = 0.5517 - 0.4791i$, the ten independent runs do not consistently recover the target frequency. Only three runs yield frequencies close to the third overtone, whose reference value is $\omega_3 = 0.5120 - 0.6903i$, while the remaining seven runs do not allow a reliable mode identification. The results exhibit a larger dispersion than in the previous experiment with $p=8$ as well as variations in the corresponding differential equation losses. Nevertheless, they indicate that increasing the polynomial degree allows the spectral PINN to explore higher-overtone solutions even when the spectral barriers remain associated with the fundamental mode and the first overtone. Table \ref{tab:schwarzschild_omega2_p9} summarizes the results.
\begin{table}[htbp]
	\centering
	\caption{Spectral PINN results for the second overtone ($n=2$)
		of gravitational perturbations of a Schwarzschild black hole
		($\ell=3$ and $M=1$), using a polynomial degree $p=9$ and
		spectral barriers associated with the fundamental mode ($n=0$)
		and the first overtone ($n=1$).}
	\label{tab:schwarzschild_omega2_p9}
	
	\small
	\setlength{\tabcolsep}{12pt}
	\renewcommand{\arraystretch}{1.3}
	\begin{tabular}{cccc}
		\toprule
		\textbf{Run}
		& $\boldsymbol{\omega^{\mathrm{PINN}}}$
		& $\boldsymbol{\mathcal{L}_{\mathrm{PDE}}}$
		& $\boldsymbol{t}$ \textbf{(s)} \\
		\midrule
		
		8  & $0.562120\!-\!0.692523i$ & $3.79\!\times\!10^{-5}$ & 5.6 \\
		2  & $0.557079\!-\!0.690143i$ & $3.19\!\times\!10^{-5}$ & 5.3 \\
		3  & $0.557096\!-\!0.690565i$ & $3.14\!\times\!10^{-5}$ & 5.3 \\
		1  & $0.547866\!-\!0.692531i$ & $2.84\!\times\!10^{-5}$ & 5.5 \\
		7  & $0.525113\!-\!0.703486i$ & $1.08\!\times\!10^{-5}$ & 7.4 \\
		6  & $0.522313\!-\!0.698134i$ & $6.65\!\times\!10^{-6}$ & 6.9 \\
		9  & $0.521672\!-\!0.696724i$ & $5.71\!\times\!10^{-6}$ & 7.0 \\
		4  & $0.519144\!-\!0.692844i$ & $3.41\!\times\!10^{-6}$ & 7.1 \\
		5  & $0.513889\!-\!0.684312i$ & $1.16\!\times\!10^{-6}$ & 8.9 \\
		10 & $0.513666\!-\!0.684198i$ & $1.16\!\times\!10^{-6}$ & 7.7 \\
		
		\midrule
		\multicolumn{3}{r}{Total time} & $66.7$ \\
		\bottomrule
	\end{tabular}
\end{table}

Table \ref{tab:res_schw} summarizes the first four QNFs that we obtain with the spectral PINN for gravitational perturbations of a Schwarzschild black hole together with reference values computed using the AIM~\cite{Cho:2011sf} and the Leaver method~\cite{Leaver:1985ax}.

\begin{table}[htbp]
	\centering
	\caption{Spectral PINN results for the first four QNFs of
		gravitational perturbations of Schwarzschild ($\ell=3$ and $M=1$).
		We show the best run per mode. Reference values were obtained
		with the AIM and the Leaver method.}
	\label{tab:res_schw}
	
	\small
	\setlength{\tabcolsep}{8pt}
	\renewcommand{\arraystretch}{1.3}
	\begin{tabular}{ccccccc}
		\toprule
		\textbf{Mode}
		& $\boldsymbol{\omega_n^{\mathrm{ref}}}$
		& $\boldsymbol{\omega_n^{\mathrm{PINN}}}$
		& $\boldsymbol{\mathcal{L}_{\mathrm{PDE}}}$
		& \textbf{\% Error Re/Im}
		& $\boldsymbol{p}$
		& $\boldsymbol{t}$ \textbf{(s)} \\
		\midrule
		
		$n=0$
		& $0.5994\!-\!0.0927i$
		& $0.5994\!-\!0.0927i$
		& $5.18\!\times\!10^{-7}$
		& $0.004/0.007$
		& $6$
		& $16.2$ \\
		
		$n=1$
		& $0.5826\!-\!0.2813i$
		& $0.5826\!-\!0.2815i$
		& $1.07\!\times\!10^{-6}$
		& $0.003/0.070$
		& $7$
		& $75.1$ \\
		
		$n=2$
		& $0.5517\!-\!0.4791i$
		& $0.5528\!-\!0.4796i$
		& $1.39\!\times\!10^{-6}$
		& $0.202/0.095$
		& $8$
		& $56.4$ \\
		
		$n=3$
		& $0.5120\!-\!0.6903i$
		& $0.5137\!-\!0.6842i$
		& $1.16\!\times\!10^{-6}$
		& $0.325/0.884$
		& $9$
		& $66.7$ \\
		
		\bottomrule
	\end{tabular}
\end{table}

The method reproduces the first four frequencies robustly with relative
differences below one percent in the examples studied and residuals near $10^{-6}$. Given the
complexity of the Regge-Wheeler equation and the small number of parameters
involved relative to conventional neural architectures, this is a meaningful
result. The accuracy nevertheless degrades monotonically with $n$: the relative
difference in the imaginary part grows from $0.007\%$ at $n=0$ to $0.884\%$ at
$n=3$, while the residual remains essentially constant. The optimization is converging
to the correct region but resolving the frequency less sharply as the mode
number rises.

The attempt to extend the sequence to $n=4$ failed in an instructive way. The
residuals of all runs remained below the convergence threshold we adopt in this
work, yet none reproduced the expected value $\omega_4 = 0.4702-0.9156\,i$, as we see in Table \ref{tab:schwarzschild_omega4}.
Several runs converged instead toward frequencies with imaginary part near
$-1.18$, close to the fifth known quasinormal frequency, while others drifted well
away from the physical spectrum. A small residual therefore does not by itself
certify that a computed value is a physical~QNF.

\begin{table}[H]
	\centering
	\caption{Spectral PINN results for the fourth overtone ($n=4$)
		of gravitational perturbations of a Schwarzschild black hole
		($\ell=3$ and $M=1$), using a polynomial degree $p=10$.
		Ten independent training runs are reported, which are ordered
		by decreasing differential equation loss.}
	\label{tab:schwarzschild_omega4}
	
	\small
	\setlength{\tabcolsep}{12pt}
	\renewcommand{\arraystretch}{1.3}
	\begin{tabular}{cccc}
		\toprule
		\textbf{Run}
		& $\boldsymbol{\omega^{\mathrm{PINN}}}$
		& $\boldsymbol{\mathcal{L}_{\mathrm{PDE}}}$
		& $\boldsymbol{t}$ \textbf{(s)} \\
		\midrule
		
		1  & $0.539079\!-\!0.887256i$ & $3.67\!\times\!10^{-5}$ & 12.6 \\
		7  & $0.349336\!-\!1.235643i$ & $6.73\!\times\!10^{-6}$ & 9.3 \\
		9  & $0.394947\!-\!1.197068i$ & $4.81\!\times\!10^{-6}$ & 8.6 \\
		5  & $0.453246\!-\!1.175941i$ & $2.65\!\times\!10^{-6}$ & 9.6 \\
		6  & $0.461781\!-\!1.177557i$ & $2.50\!\times\!10^{-6}$ & 10.3 \\
		4  & $0.465452\!-\!1.178477i$ & $2.42\!\times\!10^{-6}$ & 10.3 \\
		10 & $0.499793\!-\!1.179600i$ & $2.18\!\times\!10^{-6}$ & 8.5 \\
		3  & $0.494675\!-\!1.177320i$ & $2.14\!\times\!10^{-6}$ & 9.5 \\
		2  & $0.490621\!-\!1.180462i$ & $2.13\!\times\!10^{-6}$ & 8.4 \\
		8  & $0.491551\!-\!1.177300i$ & $2.13\!\times\!10^{-6}$ & 9.4 \\
		
		\midrule
		\multicolumn{3}{r}{Total time} & $96.5$ \\
		\bottomrule
	\end{tabular}
\end{table}
Table \ref{tab:schwarzschild_success_rates} summarizes the QNF recovery rates obtained for different polynomial degrees. For $p=6$, the spectral PINN successfully recovers the fundamental mode in six out of ten runs, while three additional runs converge to the first overtone. Increasing the polynomial degree to $p=7$ allows the recovery of the target first overtone in four runs, whereas the remaining six converge to the second overtone. A particularly encouraging result is obtained for $p=8$, where all ten independent runs recover the target second overtone, demonstrating a high degree of consistency across independent initializations. However, increasing the polynomial degree further to $p=9$, while introducing an additional spectral barrier to exclude the first overtone, does not lead to the recovery of the target mode. Instead, the resulting frequencies are associated with the third overtone although with considerable dispersion across runs. Finally, for $p=10$, no reliable QNF recovery is obtained. These results indicate that increasing the polynomial degree does not necessarily improve the recovery of higher overtones. Rather, the effectiveness of the method depends on the interplay between the polynomial degree and the spectral constraints imposed during training. In particular, the $p=8$ experiment demonstrates that the proposed approach can recover the target second overtone with remarkable consistency, whereas the $p=9$ and $p=10$ results highlight the challenges associated with extending the method to higher modes.
\begin{table}[H]
	\centering
	\caption{QNF recovery rates for gravitational perturbations of
		the Schwarzschild black hole ($\ell=3$ and $M=1$).
		The number of runs recovering the target mode and other
		identifiable modes is reported for each polynomial degree
		together with the corresponding recovery rates.
		In the third column, the notation $n=k:m$ indicates that
		the mode with overtone number $n=k$ was recovered in $m$
		independent runs. The label ``unidentified'' denotes runs
		in which no reliable mode could be identified.}
	\label{tab:schwarzschild_success_rates}
	
	\small
	\setlength{\tabcolsep}{6pt}
	\renewcommand{\arraystretch}{1.3}
	\begin{tabular}{ccccc}
		\toprule
		\shortstack{\textbf{Polynomial}\\\textbf{Degree}}
		& \shortstack{\textbf{Target}\\\textbf{Mode}}
		& \textbf{Recovered Modes (Number of Runs)}
		& \shortstack{\textbf{Target QNF}\\\textbf{Recovery}}
		& \shortstack{\textbf{Any QNF}\\\textbf{Recovery}} \\
		\midrule
		
		$p\!=\!6$
		& $n\!=\!0$
		& $n\!=\!0:6,\;n\!=\!1:3,\;\text{unidentified}:1$
		& $6/10\;(60\%)$
		& $9/10\;(90\%)$ \\
		
		$p\!=\!7$
		& $n\!=\!1$
		& $n\!=\!1:4,\;n\!=\!2:6$
		& $4/10\;(40\%)$
		& $10/10\;(100\%)$ \\
		
		$p\!=\!8$
		& $n\!=\!2$
		& $n\!=\!2:10$
		& $10/10\;(100\%)$
		& $10/10\;(100\%)$ \\
		
		$p\!=\!9$
		& $n\!=\!2$
		& $n\!=\!3:3,\;\text{unidentified}:7$
		& $0/10\;(0\%)$
		& $3/10\;(30\%)$ \\
		
		$p\!=\!10$
		& $n\!=\!4$
		& No reliable mode identification
		& $0/10\;(0\%)$
		& $0/10\;(0\%)$ \\
		
		\bottomrule
	\end{tabular}
\end{table}
Finally, Appendix~\ref{app:comparison} presents a comparison between the proposed spectral PINN and conventional PINN approaches for the system under consideration.

\subsection{DRBTZ Black Hole}
\label{sec:res_drbtz}

Table \ref{tab:res_drbtz} presents the results for the QNFs of the Klein--Gordon field in the
DRBTZ black hole introduced in Section~\ref{sec:drbtz} for the configuration $r_+=100$, $r_-=80$ and $m=3/4$. For each mode, ten independent training runs are performed, and the best result is selected according to the proposed reproducibility criterion. The QNFs of this system are purely
imaginary, so we freeze the real part of $\omega$ during training and the search
reduces to a single dimension. We take the reference values from Table 11 of Ref.
\cite{Gutierrez-Davila:2022cna}, where the authors compute them with the
AIM and the Horowitz--Hubeny method~\cite{Horowitz:1999jd}.

\begin{table}[htbp]
	\centering
	\caption{Spectral PINN results for the first ten QNFs of the
		Klein--Gordon field in the DRBTZ black hole. We show the best
		run per mode. The fifth column reports the relative error
		with respect to the AIM values.}
	\label{tab:res_drbtz}
	
	\small
	\setlength{\tabcolsep}{10pt}
	\renewcommand{\arraystretch}{1.3}
	\begin{tabular}{ccccccc}
		\toprule
		\textbf{Mode}
		& $\boldsymbol{\omega_n^{\mathrm{PINN}}}$
		& $\boldsymbol{\omega_n^{\mathrm{AIM}}}$
		& $\boldsymbol{\mathcal{L}_{\mathrm{PDE}}}$
		& \textbf{\% Error}
		& $\boldsymbol{p}$
		& $\boldsymbol{t}$ \textbf{(s)} \\
		\midrule
		
		$n=0$ & $-42.980i$ & $-42.980i$
		& $4.87\!\times\!10^{-13}$ & $0.0000$ & $5$ & $13.3$ \\
		
		$n=1$ & $-80.807i$ & $-80.834i$
		& $2.72\!\times\!10^{-12}$ & $0.0334$ & $6$ & $27.2$ \\
		
		$n=2$ & $-118.611i$ & $-118.571i$
		& $9.04\!\times\!10^{-14}$ & $0.0337$ & $7$ & $14.8$ \\
		
		$n=3$ & $-156.389i$ & $-156.151i$
		& $1.44\!\times\!10^{-13}$ & $0.1524$ & $8$ & $38.6$ \\
		
		$n=4$ & $-194.095i$ & $-193.513i$
		& $4.13\!\times\!10^{-13}$ & $0.3008$ & $9$ & $13.7$ \\
		
		$n=5$ & $-231.761i$ & $-230.580i$
		& $4.05\!\times\!10^{-12}$ & $0.5122$ & $10$ & $18.0$ \\
		
		$n=6$ & $-269.360i$ & $-267.270i$
		& $1.97\!\times\!10^{-13}$ & $0.7820$ & $11$ & $20.0$ \\
		
		$n=7$ & $-306.945i$ & $-303.524i$
		& $1.43\!\times\!10^{-12}$ & $1.1271$ & $12$ & $17.1$ \\
		
		$n=8$ & $-344.567i$ & $-339.355i$
		& $2.71\!\times\!10^{-13}$ & $1.5359$ & $13$ & $21.7$ \\
		
		$n=9$ & $-382.021i$ & $-374.891i$
		& $1.11\!\times\!10^{-12}$ & $1.9019$ & $14$ & $21.3$ \\
		
		\bottomrule
	\end{tabular}
\end{table}
This is the longest sequence of overtones we obtain, and its behavior differs
from that of the other two systems in one important respect: the residual does
not degrade significantly with the mode number. It remains between $10^{-14}$ and $10^{-12}$
across all ten modes, with no systematic trend, whereas in the P\"oschl--Teller potential, the
success rate falls with $n$, and in the Schwarzschild black hole, the accuracy does. The reduced
dimensionality of the search, which follows from the purely imaginary character
of the spectrum, appears to be what makes the difference.
To complement these results, Table \ref{tab:drbtz_success_rates} reports the QNF recovery rates across the ten independent runs for each mode, providing an assessment of the reproducibility of the method.
\begin{table}[H]
	\centering
	\caption{QNF recovery rates for the DRBTZ black hole.
		The number of runs recovering the target mode and other
		identifiable modes is reported for each mode together
		with the corresponding recovery rates. Reference
		frequencies are obtained using AIM.}
	\label{tab:drbtz_success_rates}
	
	\small
	\setlength{\tabcolsep}{8pt}
	\renewcommand{\arraystretch}{1.3}
	\begin{tabular}{ccccc}
		\toprule
		\textbf{Mode}
		& \shortstack{\textbf{Reference}\\\textbf{QNF}}
		& \textbf{Recovered Modes (Number of Runs)}
		& \shortstack{\textbf{Target QNF}\\\textbf{Recovery}}
		& \shortstack{\textbf{Any QNF}\\\textbf{Recovery}} \\
		\midrule
		
		$n\!=\!0$
		& $-42.980i$
		& $n\!=\!0:7,\;\text{unidentified}:3$
		& $7/10\;(70\%)$
		& $7/10\;(70\%)$ \\
		
		$n\!=\!1$
		& $-80.834i$
		& $n\!=\!1:10$
		& $10/10\;(100\%)$
		& $10/10\;(100\%)$ \\
		
		$n\!=\!2$
		& $-118.571i$
		& $n\!=\!2:10$
		& $10/10\;(100\%)$
		& $10/10\;(100\%)$ \\
		
		$n\!=\!3$
		& $-156.151i$
		& $n\!=\!3:10$
		& $10/10\;(100\%)$
		& $10/10\;(100\%)$ \\
		
		$n\!=\!4$
		& $-193.513i$
		& $n\!=\!4:10$
		& $10/10\;(100\%)$
		& $10/10\;(100\%)$ \\
		
		$n\!=\!5$
		& $-230.580i$
		& $n\!=\!5:10$
		& $10/10\;(100\%)$
		& $10/10\;(100\%)$ \\
		
		$n\!=\!6$
		& $-267.270i$
		& $n\!=\!6:10$
		& $10/10\;(100\%)$
		& $10/10\;(100\%)$ \\
		
		$n\!=\!7$
		& $-303.524i$
		& $n\!=\!7:10$
		& $10/10\;(100\%)$
		& $10/10\;(100\%)$ \\
		
		$n\!=\!8$
		& $-339.355i$
		& $n\!=\!8:10$
		& $10/10\;(100\%)$
		& $10/10\;(100\%)$ \\
		
		$n\!=\!9$
		& $-374.891i$
		& $n\!=\!9:10$
		& $10/10\;(100\%)$
		& $10/10\;(100\%)$ \\
		
		\bottomrule
	\end{tabular}
\end{table}
Reading the three systems together brings out a pattern that no single one makes
visible. The degree required to resolve a given mode does not depend on the mode
number alone. For the DRBTZ black hole, the degree follows $p=n+5$ across all ten
modes, and for Schwarzschild, it follows $p=n+6$ across the four frequencies we obtain; in
both cases, the offset is constant.

Each additional overtone costs one more Chebyshev coefficient in every case, but the baseline
degree needed before the first mode can be resolved is different for the three examples studied, and it
tracks the algebraic complexity of the coefficients, multiplying $\chi'$ and $\chi$ in
the equation for the regular part rather than any property of the spectrum. This suggests
that the spectral bias we observe is a property of the equation being solved rather than 
of the mode being sought. According to the literature reviewed, conventional PINN approaches have not previously been applied to calculate the QNFs of the Klein–Gordon field in the dimensionally reduced BTZ black hole. Our results demonstrate that the proposed spectral PINN approach can recover ten consecutive QNFs in this system, including excited modes up to $n=9$, extending the application of PINN-based methods to this setting.

The degree also carries a cost. Raising $p$ improves the accuracy that the expansion
can reach, but it enlarges the parameter space and lowers the fraction of runs
that converge, as Table \ref{tab:res_pt_n6} shows for the P\"oschl--Teller potential at $n=6$.
This trade-off, rather than any hard ceiling, is what currently limits the number of QNFs that the proposed method produces. 

\section{Conclusions}
\label{sec:conclusions}
We have shown that spectral PINNs allow us to compute excited
QNFs, and not only the fundamental one, in contrast to conventional PINNs~\cite{Cornell:2022enn,Luna:2022rql,AitHaddou:2023,Patel:2024,Cornell:2024azz,Luna:2024spo,Lobos:2025}. Replacing the neural
representation of the regular part by an expansion in Chebyshev polynomials, and
combining it with an anticollapse term, sigmoid barriers acting on the complex
frequency and a hybrid HAdamD/L-BFGS optimization, we recover the first six
overtones of the P\"oschl--Teller potential to machine precision, the first four
QNFs of gravitational perturbations of the Schwarzschild black hole, and ten
consecutive frequencies of the Klein--Gordon field in the DRBTZ black hole. The
trainable parameters are a few tens rather than several thousand, and the
training times run from seconds to a few minutes per mode on a desktop machine.
The spectral representation we build on was introduced by Pombo {et~al.}
\cite{Pombo:2025urp} for the fundamental mode; here, we extend it to sequences of
overtones through the anticollapse and barrier terms, and we accompany it with a
reproducibility criterion that decides when a computed frequency can be accepted as reliable.

The starting point was an observation about the P\"oschl--Teller potential: once
the asymptotic factors carrying the boundary conditions are extracted, the
remaining regular part is a polynomial whose degree tracks the mode number
directly. This suggested that the information identifying an excited mode is not confined to the frequency; it is also encoded in the functional structure of the radial solution, and that a representation encoding that structure would serve
better than additional penalty terms acting on the loss surface. The results
support this reading. For $n=2$ in the P\"oschl--Teller potential, the trained coefficients
reproduce the analytic radial polynomial exactly, so the method converges to the
eigenfunction and not merely to the eigenvalue. In this class of spectral
problems, the choice of representation matters as much as the optimization
algorithm: much of the difficulty of training arises from how the solution is
parameterized rather than from the complexity of the model.

A second contribution concerns validation. Because the initialization makes the
optimization stochastic, we accept a frequency only when it appears reproducibly
across independent runs and is associated with the lowest residuals obtained.
The P\"oschl--Teller potential results for $n=6$ show why this matters: the runs reaching the
analytic value separate from the rest by seven orders of magnitude in the
residual. The Schwarzschild black hole results for $n=4$ show the converse and are more
instructive still, since every run there satisfies the residual threshold while none
reproduced the expected frequency. A small
residual therefore does not certify a physical quasinormal frequency, whether
the departure is abrupt or gradual, and reproducibility across runs together with
an independent physical check remains necessary. Related selection procedures
have been used to track eigenbranches under parameter continuation, but we are
not aware of a comparable reproducibility criterion in the literature on PINNs
applied to quasinormal~modes.

The principal limitation we encounter is spectral bias, and the three systems
together make its origin quantitative. The degree of the polynomial required to resolve a given
mode follows $p=n$ for the P\"oschl--Teller potential, $p=n+5$ for the DRBTZ black hole and
$p=n+6$ for the Schwarzschild black hole. Each additional overtone costs exactly one more Chebyshev coefficient in all
three problems; what differs is the baseline degree needed to resolve even the
fundamental mode. For the P\"oschl--Teller potential, this offset is zero because its regular part is exactly a polynomial and the ansatz matches the solution term by term, while
the other two spend five and six coefficients before the expansion can represent
even the ground state. Those coefficients encode no mode structure: they
compensate for the algebraic form of the coefficients of the equation for the regular part. The limitation is therefore associated with the equation being solved rather than to the
order of the mode being sought, and overcoming it is the central open problem
this work begins to explore.

An additional feature of the proposed method is its potential
applicability to a broader class of problems. Once the differential
equation governing the regular part of the solution has been
identified, the spectral PINN framework can be constructed and
applied by optimizing the polynomial coefficients together with
the unknown frequency. In this regard, the method shares a
common feature with the AIM~\cite{Cho:2011sf} and
pseudospectral methods~\cite{Jansen:2017oag}, which also rely on the differential
equation satisfied by the function under consideration. 

The spectral PINN method is currently under development, and our
results show that it can be used to calculate excited QNFs in the
three illustrative systems considered in this work. Nevertheless,
we note that the number of QNFs obtained is still small compared
with those determined using other methods, such as AIM~\cite{Cho:2011sf}, Leaver's 
continued fraction method~\cite{Leaver:1985ax}, the Horowitz--Hubeny method~\cite{Horowitz:1999jd}, and
conventional spectral techniques~\cite{Jansen:2017oag}. Therefore, we consider that the
spectral PINN method may be useful in problems where only the first
few frequencies need to be calculated. Further improvements to the
method are also desirable to increase its performance and extend
the number of QNFs that can be reliably recovered.

Several directions follow naturally. A systematic study of the hyperparameter
space is the most immediate, covering not only the degree of the expansion but
the number and distribution of collocation points, the weights of each term in
the loss function, their scheduling, and the parameters controlling the shape of
the barriers. Optimizers designed specifically for spectral PINNs, able to
exploit the structure of the complex polynomial coefficients, appear
particularly promising. Other orthogonal bases such as Legendre, Laguerre or
Jacobi polynomials may prove better suited to equations whose coefficients are
algebraically involved, which is precisely where the offset is largest and the
present method struggles. A further question is whether the offset can be
predicted in advance from the coefficient functions themselves, which would turn
a diagnostic into a design criterion. Finally, extending this method to Kerr and
Reissner--Nordstr\"om spacetimes would test it against the geometries of greatest
observational interest.

\section*{Author Contributions}

B.C.V. and A.L.-O. participated in writing, calculations,
and discussion of the obtained results. Code development
and numerical results, B.C.V. All authors have read and
agreed to the published version of the manuscript.
\section*{Funding}
This work was supported by SECIHTI M\'exico, SNII M\'exico, EDI IPN, COFAA IPN, and Research Project IPN SIP 20260546. Brandon Cer\'on Vega appreciates the support of a scholarship awarded by SECIHTI M\'exico.

\section*{Data availability}
The code and numerical data supporting the findings of this study are openly available on GitHub
	at \url{https://github.com/brandoncerveg/SpectralPinns-QNFs} (accessed on 18 November 2026). 
\section*{Conflicts of interest}
The authors declare no conflicts of interest.

	\appendix
	
	\section{Ablation Study}
	\label{app:ablation}
	An ablation study was conducted to investigate the individual contributions of the anticollapse term and the spectral barriers to the recovery of the first overtone $n=1$ of gravitational perturbations of a Schwarzschild black hole. To this end, four configurations were considered, corresponding to the inclusion or removal of these auxiliary terms while keeping all other experimental parameters fixed. As summarized in Table \ref{tab:schwarzschild_ablation_setup}, each configuration consisted of ten independent training runs, resulting in a total of forty runs.
\begin{table}[H]
	\centering
	\caption{Experimental configurations considered in the ablation
		study for gravitational perturbations of a Schwarzschild black
		hole. Each configuration consists of ten independent training
		runs for a total of forty runs.}
	\label{tab:schwarzschild_ablation_setup}
	
	\small
	\setlength{\tabcolsep}{4pt}
	\renewcommand{\arraystretch}{1.3}
	\begin{tabular}{ccccc}
		\toprule
		\textbf{Configuration}
		& \textbf{Anticollapse Term}
		& \textbf{Spectral Barriers}
		& $\boldsymbol{\mathcal{L}_{\mathrm{PDE}}}$
		& \textbf{Runs} \\
		\midrule
		
		A & Active   & Active   & Active & 10 \\
		B & Disabled & Active   & Active & 10 \\
		C & Active   & Disabled & Active & 10 \\
		D & Disabled & Disabled & Active & 10 \\
		
		\bottomrule
	\end{tabular}
	
	\par\medskip
	
	\parbox{0.95\linewidth}{%
		\small
		\justifying
		All configurations use the same physical parameters,
		network architecture, collocation points, optimization
		strategy, and training hyperparameters. Only the auxiliary
		loss terms are modified. The differential equation loss
		remains active in all configurations.
		\par
	}
\end{table}

	Although the first overtone was the target mode, some training runs converged to solutions corresponding to the fundamental mode $n=0$ or the second overtone $n=2$. These outcomes are also reported to assess the ability of each configuration to identify the target mode rather than merely finding a solution to the differential equation.
	
	The results presented in Table \ref{tab:schwarzschild_mode_identification} reveal a clear distinction between minimizing the differential equation residual and recovering the target QNF. In particular, configuration D, which relies exclusively on the differential equation residual, recovered the fundamental mode in all ten independent runs. Although all configurations produced solutions with differential equation losses below $10^{-4}$, configuration D did not recover the first overtone in any run. This indicates that obtaining a small differential equation residual does not necessarily guarantee the identification of the desired QNF, as discussed in previous~sections.

	The differential equation loss assessment presented in Table \ref{tab:schwarzschild_convergence} provides further insight into the numerical behavior of the four configurations. All forty runs achieved a final differential equation loss below $10^{-4}$. However, a more stringent threshold of $10^{-6}$ was reached only in configurations C and D, with eight and ten runs, respectively. In contrast, none of the runs in configurations A and B reached this threshold. These results show that the magnitude of the differential equation loss varies considerably across configurations, although a small residual alone does not determine which QNF is recovered.
	
\begin{table}[htbp]
	\centering
	\caption{Quasinormal mode identification results for the
		Schwarzschild spacetime. The number of runs recovering
		each mode and the corresponding success rates are reported.}
	\label{tab:schwarzschild_mode_identification}
	
	\small
	\setlength{\tabcolsep}{10pt}
	\renewcommand{\arraystretch}{1.3}
	\begin{tabular}{cccccc}
		\toprule
		\textbf{Quasinormal Mode}
		& \textbf{Reference Frequency}
		& \textbf{A}
		& \textbf{B}
		& \textbf{C}
		& \textbf{D} \\
		\midrule
		
		Fundamental ($n=0$)
		& $0.5994\!-\!0.0927i$
		& $0\;(0\%)$
		& $0\;(0\%)$
		& $8\;(80\%)$
		& $10\;(100\%)$ \\
		
		First overtone ($n=1$)
		& $0.5826\!-\!0.2813i$
		& $3\;(30\%)$
		& $1\;(10\%)$
		& $1\;(10\%)$
		& $0\;(0\%)$ \\
		
		Second overtone ($n=2$)
		& $0.5517\!-\!0.4791i$
		& $7\;(70\%)$
		& $9\;(90\%)$
		& $1\;(10\%)$
		& $0\;(0\%)$ \\
		
		\bottomrule
	\end{tabular}
\end{table}

\begin{table}[htbp]
	\centering
	\caption{PDE residual assessment for the Schwarzschild
		ablation study. The number of independent runs satisfying
		each residual threshold is reported for every configuration.}
	\label{tab:schwarzschild_convergence}
	
	\small
	\setlength{\tabcolsep}{12pt}
	\renewcommand{\arraystretch}{1.3}
	\begin{tabular}{ccccc}
		\toprule
		\textbf{PDE Residual Threshold}
		& \textbf{A}
		& \textbf{B}
		& \textbf{C}
		& \textbf{D} \\
		\midrule
		
		$\mathcal{L}_{\mathrm{PDE}}<10^{-4}$
		& $10/10$ & $10/10$ & $10/10$ & $10/10$ \\
		
		$\mathcal{L}_{\mathrm{PDE}}<10^{-6}$
		& $0/10$ & $0/10$ & $8/10$ & $10/10$ \\
		
		\bottomrule
	\end{tabular}
	
	\par\medskip
	
	\parbox{0.95\linewidth}{%
		\small
		\justifying
		Each configuration comprises ten independent training runs.
		The reported values indicate the number of runs whose final
		differential equation loss falls below the corresponding
		threshold. These thresholds provide a quantitative assessment
		of the differential-equation residual. The identification of
		consistent frequency solutions is assessed separately by
		comparing the frequencies obtained across independent runs,
		considering both their numerical agreement and the
		corresponding differential equation losses.
		\par
	}
\end{table}

	In addition to the differential equation loss, the consistency of the frequencies obtained across independent runs was examined. This assessment considers the agreement between the resulting frequencies together with their corresponding differential equation losses. Following the selection procedure described in the previous sections, among the solutions exhibiting consistent behavior, the QNF associated with the lowest differential equation loss is selected.
	
	The comparison between configurations A and B suggests that the anticollapse term may contribute to the recovery of the first overtone when the spectral barriers are present. Upon removing the anticollapse term, the corresponding recovery rate decreased from $30\%$ in configuration A to $10\%$ in configuration B. Similarly, comparing configurations A and C shows that the recovery rate of the first overtone decreased from $30\%$ to $10\%$ when the spectral barriers were disabled. In the latter configuration, eight out of ten runs recovered the fundamental mode, while one recovered the first overtone and another recovered the second overtone.
	\section{Comparison with a Conventional PINN}
	\label{app:comparison}
	To evaluate the practical advantages of the proposed method, the spectral PINN was compared with a conventional PINN for calculating the fundamental QNF of the gravitational perturbations of a Schwarzschild black hole. Both implementations were executed using the same software environment described in Section~\ref{sec:results}.
	The conventional PINN employs a multilayer perceptron with sinusoidal activation functions and was trained for 20,000 epochs, whereas the spectral PINN uses a degree-6 polynomial expansion and a validation procedure based on ten independent runs, as described in Section~\ref{sec:methodology}.
	
	Table \ref{tab:pinn_comparison} summarizes the results of this comparison. The polynomial representation substantially reduces the number of trainable parameters and the accumulated training time while yielding a frequency close to the reference value. Furthermore, the independent-run procedure provides an explicit means of assessing the consistency of the resulting frequencies, which is not part of the single conventional PINN run considered here.
\begin{table}[htbp]
	\centering
	\caption{Comparison between the conventional PINN and the
		proposed spectral PINN procedure for the fundamental QNF
		of a Schwarzschild black hole.}
	\label{tab:pinn_comparison}
	
	\small
	\setlength{\tabcolsep}{12pt}
	\renewcommand{\arraystretch}{1.3}
	\begin{tabular}{ccc}
		\toprule
		\textbf{Metric}
		& \textbf{Conventional PINN}
		& \textbf{Spectral PINN} \\
		\midrule
		
		Representation
		& Sinusoidal MLP
		& Degree-6 polynomial \\
		
		Trainable parameters
		& 2856
		& 16 \\
		
		Independent runs
		& 1
		& 10 \\
		
		Relative frequency error
		& $0.0110\%$
		& $0.00444\%$ \\
		
		Training time per run
		& 93 s
		& 1.5--2.0 s \\
		
		Total training time
		& 93 s
		& $\approx\!16$ s \\
		
		Frequency validation
		& Single-run result
		& Cross-run consistency \\
		
		\bottomrule
	\end{tabular}
\end{table}

	Overall, these results show that for the problem considered, the spectral PINN combines a substantially lower-dimensional representation with reduced training time and an explicit procedure for assessing the consistency of the computed frequencies. Moreover, the spectral formulation enables the reproducible calculation of excited QNFs, addressing the limitations identified in the conventional unsupervised PINN approach. Owing to the fact that the use of PINNs and spectral PINNs for computing QNFs is still under study and continuous improvement, the aim of this work is not compare their performance with conventional numerical methods for computing QNFs but rather to demonstrate the potential of this formulation to improve computational efficiency and extend the capabilities of spectral PINNs for the calculation of excited QNFs.

\end{document}